\documentclass[11pt,letterpaper]{article}
\usepackage[letterpaper,hmargin=1.18in,top=1.02in,bottom=1.05in,footskip=28pt]{geometry}
\usepackage[T1]{fontenc}
\usepackage{lmodern}
\usepackage{amsmath,amssymb,amsthm,mathtools}
\usepackage{booktabs,microtype}
\usepackage[backend=bibtex,style=authoryear,natbib=true,sorting=nyt,
  maxcitenames=2,maxbibnames=99,maxsortnames=1,uniquelist=false,
  dashed=false,doi=false]{biblatex}
\DeclareDelimFormat[parencite]{nameyeardelim}{\addcomma\space}
\DeclareDelimFormat[bib]{finalnamedelim}{\addcomma\space\bibstring{and}\space}
\DeclareFieldFormat[article,inproceedings,unpublished]{title}{%
  \iffieldundef{doi}{#1}{\href{https://doi.org/\thefield{doi}}{#1}}}
\DeclareFieldFormat{eprint:arxiv}{%
  \href{https://arxiv.org/abs/#1}{\iffieldundef{usera}{arXiv:#1}{\thefield{usera}}}}
\DeclareFieldFormat{pages}{#1}
\DeclareFieldFormat[article]{number}{\mkbibparens{#1}}
\DeclareFieldFormat[inproceedings]{eid}{article~#1}
\renewbibmacro*{in:}{\ifentrytype{article}{}{\bibstring{in}\space}}
\renewbibmacro*{volume+number+eid}{%
  \setunit{\addcomma\space}\printfield{volume}\printfield{number}%
  \setunit{\addcomma\space}\printfield{eid}}
\renewbibmacro*{series+number}{%
  \setunit{\addcomma\space}\printfield{series}\setunit*{\addspace}\printfield{number}}

\usepackage{xcolor,tikz}
\usetikzlibrary{arrows.meta,decorations.pathreplacing}
\usepackage[font=small,labelfont=bf,labelsep=period]{caption}
\usepackage{placeins,needspace}
\usepackage[colorlinks=true,allcolors=blue,
  pdftitle={Social Learning on Deterministic Networks},
  pdfauthor={Tohya Sugano},bookmarksnumbered=true]{hyperref}

\IfFormatAtLeastTF{2026-06-01}{}{%
  \ifdefined\pdfglyphtounicode
    \pdfglyphtounicode{parenleftbig}{0028 FE01}
    \pdfglyphtounicode{parenrightbig}{0029 FE01}
    \pdfglyphtounicode{parenleftBigg}{0028 FE04}
    \pdfglyphtounicode{parenrightBigg}{0029 FE04}
    \pdfglyphtounicode{bracketleftbig}{005B FE01}
    \pdfglyphtounicode{bracketrightbig}{005D FE01}
    \pdfglyphtounicode{braceleftbig}{007B FE01}
    \pdfglyphtounicode{bracerightbig}{007D FE01}
    \pdfglyphtounicode{ceilingleftbig}{2308 FE01}
    \pdfglyphtounicode{ceilingrightbig}{2309 FE01}
    \pdfglyphtounicode{ceilingleftbigg}{2308 FE03}
    \pdfglyphtounicode{ceilingrightbigg}{2309 FE03}
    \pdfglyphtounicode{vextendsingle}{20D3}
    \pdfglyphtounicode{summationtext}{2211 FE01}
    \pdfglyphtounicode{summationdisplay}{2211 FE02}
    \pdfglyphtounicode{productdisplay}{220F FE02}
    \pdfglyphtounicode{integraldisplay}{222B FE02}
    \pdfglyphtounicode{uniondisplay}{22C3 FE02}
    \pdfglyphtounicode{tildewide}{02DC FE01}
    \pdfglyphtounicode{radicalBig}{221A FE02}
  \fi
}

\newtheorem{theorem}{Theorem}
\newtheorem{lemma}{Lemma}
\newtheorem{proposition}{Proposition}
\newcommand{\Prob}{\mathbb{P}}
\newcommand{\E}{\mathbb{E}}
\newcommand{\one}{\mathbf{1}}
\newcommand{\eps}{\varepsilon}
\newcommand{\cov}{\operatorname{Cov}}
\newcommand{\blo}{\underline{\beta}}
\newcommand{\bhi}{\overline{\beta}}
\newcommand{\Psig}{\mathbb{P}_{\sigma}}
\title{\vspace{-2em}Social Learning on Deterministic Networks\thanks{This work was supported by JSPS KAKENHI Grant Number JP26KJ0926 and JST ERATO Grant Number JPMJER2301.}}
\author{Tohya Sugano\thanks{Graduate School of Economics, The University of Tokyo, 7-3-1 Hongo, Bunkyo-ku, Tokyo 113-0033, Japan. \texttt{sugano-tohya1011@g.ecc.u-tokyo.ac.jp}.}}
\date{\normalsize \today}

\begin{document}
\maketitle
\vspace{-1em}
\begin{abstract}
It was an open question whether a deterministic observation network could
achieve asymptotic learning when private signals are bounded. We show
that there exists a deterministic network on which asymptotic learning
occurs in every Bayesian equilibrium if and only if each action is
strictly optimal for the first agent with positive probability. The
challenge is that agents who reveal new information must themselves
learn. In our construction, after every history, there is a group of
agents who respond to their private signals, allowing later agents to
learn from their actions. Although the network is fixed in advance, which
group plays this role depends on the realized action history, and thus
the probability that any given agent becomes a supplier of new information
tends to zero even as the number of such suppliers grows without bound.
\end{abstract}

\medskip
\noindent{\small Keywords: Social learning, information cascades, observation networks, bounded beliefs}

\section{Introduction}\label{sec:intro}

When private signals are bounded, observing the entire history of actions
can prevent society from learning the true state. Once the evidence from
past actions becomes sufficiently strong, agents find it optimal to ignore
their private signals. Subsequent actions then reveal no new information,
and an incorrect decision may persist indefinitely
\citep{Banerjee,BHW,SmithSorensen}. \citet{ADLO} show that asymptotic
learning is nevertheless possible on networks in which agents observe
randomly chosen sets of predecessors. The probability that the \(n\)th
agent chooses correctly can converge to one even when private signals are
bounded. \citet{BHTW} ask whether there exists a deterministic network that
achieves asymptotic learning for even one bounded signal
distribution.

To see why randomness might matter, consider a network in which some agents
observe no predecessors and therefore act on their private information
alone. In an example of \citet{ADLO}, the
probability that an agent observes no one tends to zero slowly enough that
infinitely many agents do so. Society thus continues to receive new
information while each agent becomes increasingly likely to benefit from
the information accumulated by her predecessors. On a deterministic
network, one might instead assign this role to agents at positions
\(2,4,8,16,\ldots\) and let everyone else observe the entire history.
The expected fraction of mistakes can then converge to zero. Yet the
probability of a mistake remains bounded away from zero along the
designated subsequence. The difficulty is that the agents who supply new
information must themselves learn.

We show that for any prior and any bounded signal structure, there exists
a deterministic network on which asymptotic learning occurs in every
Bayesian equilibrium if and only if each action is strictly optimal for
the first agent with positive probability. Necessity is immediate. If the
first agent can optimally choose the same action regardless of her private
signal, her decision conveys no information, and every subsequent agent
can do the same. The surprising part is sufficiency. In every nontrivial
case, we can construct a deterministic network that guarantees asymptotic
learning. In particular, when the two states are equally likely, such a
network exists for every informative signal structure.

The key to our construction is that who observes whom is fixed in advance,
but who supplies new information depends on the realized history of
actions. We divide agents into groups that observe different subsets of
past decisions. We choose these subsets so that, after every history, at
least one group faces a sufficiently close decision for many of its
members to respond to their private signals. Which groups face such a
decision varies with the history. In \citet{ADLO}, uncertainty about who
supplies new information arises from exogenous randomness in the network.
In our construction, this uncertainty arises endogenously from the agents'
own decisions. In both cases, society continues to receive new information
even as the ex ante probability that an agent supplies it vanishes over
time.

An important feature of the construction is that later agents can identify
informative predecessors before observing their decisions. To illustrate,
suppose that four customers decide whether to buy a product without
observing one another. Quality is equally likely to be high or low.
Conditional on quality, customers' private assessments are independent
and each is correct with probability \(2/3\). Six subsequent customers
each observe a different pair of the first four decisions. If three of
the first four customers buy and one declines, three of the next six
observe two purchases and buy regardless of their own assessments. The
other three observe a purchase and a refusal and follow their own
assessments. A later customer who knows the first four decisions can
identify precisely which three customers will reveal their private
information. In our construction, every sufficiently late agent can
similarly identify a growing sample of informative decisions. Conditional
on the preceding history and the state, the decisions in this sample are
independent. This is how even the agents who supply new information can
themselves learn.

If all four customers buy, however, each of the next six customers buys
regardless of her own assessment. A central difficulty in our construction
is to ensure that new information continues to enter even after a history
of unanimous actions. When customers themselves observe earlier decisions,
a sequence of purchases can be evidence of an unobserved refusal. A
customer may draw this inference even if all her predecessors have in fact
bought the product. This inference can offset the evidence in favor of
high quality and make her own assessment decisive.

\Needspace{3\baselineskip}
Our construction allows the network to depend on the signal structure.
Can a single deterministic network guarantee asymptotic learning for all
bounded signal structures? We show that the answer is no, even when the
two states are equally likely. For every deterministic network, there
exists a binary signal structure for which learning fails in every
equilibrium. This failure can arise with arbitrarily accurate private
signals. If, however, private signals are uniformly bounded and provide
sufficiently strong evidence in each direction with uniformly positive
probability, a single network can achieve asymptotic learning uniformly
across these signal structures.

Section~\ref{sec:model} presents the model and states the main result.
Section~\ref{sec:example} illustrates how unanimous actions can be evidence
of unobserved dissent. Section~\ref{sec:results} builds on this insight
to construct a deterministic network that achieves asymptotic learning
and derives a bound on the rate of learning. Section~\ref{sec:universal}
examines when a single network can achieve learning across different
signal structures. Section~\ref{sec:conclusion} concludes.

\paragraph{Related literature.}
Our result complements the literature on how observation networks
facilitate social learning. \citet{ADLO} establish asymptotic learning
with bounded private beliefs on certain stochastic networks. Other
approaches introduce randomness in the links of a lattice
\citep{ArieliMueller} or in the order of decisions on a fixed graph
\citep{Bahar}. In our setting, both the observation network and the
order of decisions are deterministic and common knowledge.

The distinction between individual and average accuracy is particularly
relevant to learning on deterministic networks. \citet{LuEtAl}
construct deterministic butterfly networks on which the expected fraction
of mistakes converges to zero as the population grows. As the example of
agents at powers of two illustrates, this criterion permits persistent
errors along an infinite subsequence. Our result requires the probability
of a correct decision to converge to one along every subsequence.

Other contributions study how information can be aggregated when agents
follow cooperative decision rules \citep{CHT}, ask questions of their
predecessors \citep{SSS}, or observe coarse signals of past actions
\citep{Xu}. \citet{Sugano} studies how strategic voting can restore
asymptotic learning with bounded private beliefs when agents observe
only past collective decisions. We retain the standard sequential learning
environment in which each agent cares only about matching the state and
observes the actual choices of specified predecessors.

\section{Model and main result}\label{sec:model}

Agents \(n=1,2,\ldots\) act in order. Agent \(n\) chooses \(x_n\in\{0,1\}\)
and receives \(\one\{x_n=\theta\}\), where the state \(\theta\in\{0,1\}\)
has prior probability \(\pi=\Prob(\theta=1)\in(0,1)\). Conditional on
\(\theta\), each agent receives an independent private signal \(s_n\) with
common distribution \(F_\theta\) on a measurable space \(S\). The two
distributions \(F_0\) and \(F_1\) are distinct and mutually absolutely
continuous.

Agent \(n\)'s neighborhood
\(B(n)\subseteq\{1,\ldots,n-1\}\) consists of the predecessors whose actions
she observes. The vector \(x_C=(x_i)_{i\in C}\) records the actions of agents
in \(C\) with their identities. The network \(G=(B(n))_{n\ge1}\) is
deterministic and, like the prior and the signal structure \((F_0,F_1)\),
is common knowledge before play.

A strategy for agent \(n\) gives the probability of choosing 1 as a function
of \(s_n\) and \(x_{B(n)}\). A Bayesian equilibrium is a strategy profile
\(\sigma\) under which each agent maximizes her expected payoff at each
observation of past actions that occurs with positive probability, for
almost every private signal. At indifference she may condition on everything
she observes and randomize privately. Randomizations are independent across
agents and independent of the state and signals. Since payoffs depend only
on the state and one's own action, choosing best responses in order gives
an equilibrium. We denote the set of equilibria by \(\Sigma\) and the law
induced by \(\sigma\) by \(\Psig\).

Agent \(n\)'s \emph{private belief} and \emph{social belief} are,
respectively,
\[
 p_n=\Prob(\theta=1\mid s_n),\qquad
 q_n=\Psig(\theta=1\mid x_{B(n)}).
\]
With \(\ell(p)=\log[p/(1-p)]\) denoting log odds and
\(L(s)=\log\big[(dF_1/dF_0)(s)\big]\) the log likelihood ratio of a signal,
conditional independence gives the posterior log odds
\begin{equation}\label{eq:decision}
 \ell(q_n)+L(s_n)
 =\ell(q_n)+\ell(p_n)-\ell(\pi).
\end{equation}
Both beliefs incorporate the prior, so the right side subtracts its log odds
once. A positive value makes action 1 strictly optimal and a negative value
makes action 0 strictly optimal.

Let \(\blo\) and \(\bhi\) be the essential infimum and supremum of \(p_n\).
We assume throughout that private beliefs are \emph{bounded}, that is,
\(0<\blo<\bhi<1\). Equivalently, there is a finite \(\Lambda\) such that
\(|L(s_n)|\le\Lambda\) almost surely. The distribution of \(p_n\) may have
atoms or gaps in its support.

\emph{Asymptotic learning} occurs in equilibrium \(\sigma\) if
\[
                 \lim_{n\to\infty}\Psig(x_n=\theta)=1 .
\]
Since both states have positive prior probability, this is equivalent to
convergence to one conditional on each state. The requirement applies along
every subsequence of agents.

\Needspace{10\baselineskip}
\begin{theorem}\label{thm:main}
Fix the prior and the signal structure. There exists a deterministic network
on which asymptotic learning occurs in every Bayesian equilibrium if and
only if
\begin{equation}\label{eq:condition}
                   \blo<\tfrac12<\bhi .
\end{equation}
In particular, if \(\pi=1/2\), every informative signal structure admits
such a network.
\end{theorem}

Condition~\eqref{eq:condition} says that an agent who observes no
predecessors strictly prefers each action with positive probability. Since
\(\ell(p_n)=\ell(\pi)+L(s_n)\), this is equivalent to
\[
 \operatorname*{ess\,inf} L(s_n)
 < -\ell(\pi) <
 \operatorname*{ess\,sup} L(s_n).
\]

Under the symmetric prior, \eqref{eq:condition} follows from
\(\E[p_n]=1/2\) and the fact that \(p_n\) is nonconstant. A sufficiently
asymmetric prior can make one action optimal for almost every signal.
For instance, if \(\blo\ge1/2\), the first agent can always choose 1.
Her action then conveys no information, so each successor can do the same.
This gives an equilibrium without learning on every network. The case
\(\bhi\le1/2\) is symmetric, proving necessity.
Appendix~\ref{app:scope} considers learning in \emph{some} equilibrium when
one of the inequalities holds with equality.

Condition~\eqref{eq:condition} ensures that the first agent responds to
private information. The question for sufficiency is how later agents can
continue to do so even after a long string of identical actions.

\section{Inferring dissent from unanimity}\label{sec:example}

In the example from the introduction, a customer wants to buy
(\(x_n=1\)) exactly when quality is high (\(\theta=1\)). The two states are
equally likely, and each private signal matches the state with
probability \(2/3\) in either state. A favorable signal doubles the odds of
high quality, and an unfavorable signal halves them. Under full observation,
the first two decisions reveal both signals if the second customer follows
her signal at a tie. Agreement puts the odds at \(4\) or \(1/4\), so every
later customer follows suit. With probability \(1/9\), both initial
customers are wrong.

With partial observation, a single refusal can keep several customers
responsive to their signals. The first four customers now see no one, and
each of the next six sees a different pair of the first four decisions.
After \((1,1,1,0)\), three customers see two purchases and buy for sure.
The other three see one purchase and one refusal, so they follow their own
signals. The position of the refusal alone tells a later observer which
three decisions will reveal signals.

If all four customers buy, every pair induces another purchase.
Every nonempty subset of the four purchases favors high quality because
each reveals a distinct favorable signal. When the buyers themselves
observe earlier decisions, however, even unanimous purchases can be
evidence of low quality.

Two customers, whose decisions are \(U_1\) and \(U_2\), each observe ten
predecessors. A third customer, whose decision is \(Y\), observes just two.
The sets of predecessors are disjoint, and each predecessor acts on her
private signal alone. The three decisions are therefore independent
conditional on quality. Including the
customers' own signals, \(U_1\) and \(U_2\) each reflect the majority of
eleven signals, and \(Y\) the majority of three. In either state the
probabilities of a correct decision are
\[
 h=\frac{640}{729}\quad\text{for each }U_i,\qquad
 w=\frac{20}{27}\quad\text{for }Y .
\]
A purchase by either better informed customer multiplies the odds by
\(r_U=h/(1-h)=640/89\), and a purchase by the less informed customer
multiplies them by \(r_Y=w/(1-w)=20/7\).

A fourth customer chooses \(V\) after seeing all three decisions. When
\(U_1\ne U_2\), \(r_Y>2\) makes \(Y\) decisive even against her own signal.
When
\(U_1=U_2\), their agreement is decisive since \(r_U^2>2r_Y\). Thus the
fourth customer strictly prefers to follow the majority.

For an observer of \(V\) and \(Y\), a purchase by the fourth customer is
better news when the less informed customer declined to buy. The refusal
reveals that both better informed customers bought.
\begin{center}
\renewcommand{\arraystretch}{1.22}
\begin{tabular}{@{}lll@{}}
\toprule
Observation & Inference about \(U_1,U_2\) & Odds of high quality \\
\midrule
\(V=1,\ Y=0\) & Both bought & \(r_U^2/r_Y\simeq18.10\)\\
\(V=1,\ Y=1\) & At least one bought &
 \(r_Y r_U(2-h)/(1+h)\simeq12.28\)\\
\bottomrule
\end{tabular}
\end{center}
In the second row, at least one of the better informed customers buys with
probability \(1-(1-h)^2\) under high quality and \(1-h^2\) under low quality.
In the first, the evidence from their agreement more than offsets the bad
news in \(Y=0\).

\Needspace{4\baselineskip}
The difference in odds lets a later observer infer a refusal without seeing
\(Y\). Now consider \(d\) additional customers. Customer \(r\) chooses
\(E_r\) after observing \(V,Y\) and a triple \(R_r\) of new decisions
based on private signals alone. The triples are disjoint across customers.
Counting her own assessment, each customer has four
independent signals beyond \(V,Y\). Four unfavorable signals divide the
odds by 16, which lies between the two entries in the table. Thus all
\(d\) customers buy when \(V=1\) and \(Y=0\). When \(V=Y=1\), a customer
declines to buy exactly when all four signals are unfavorable.

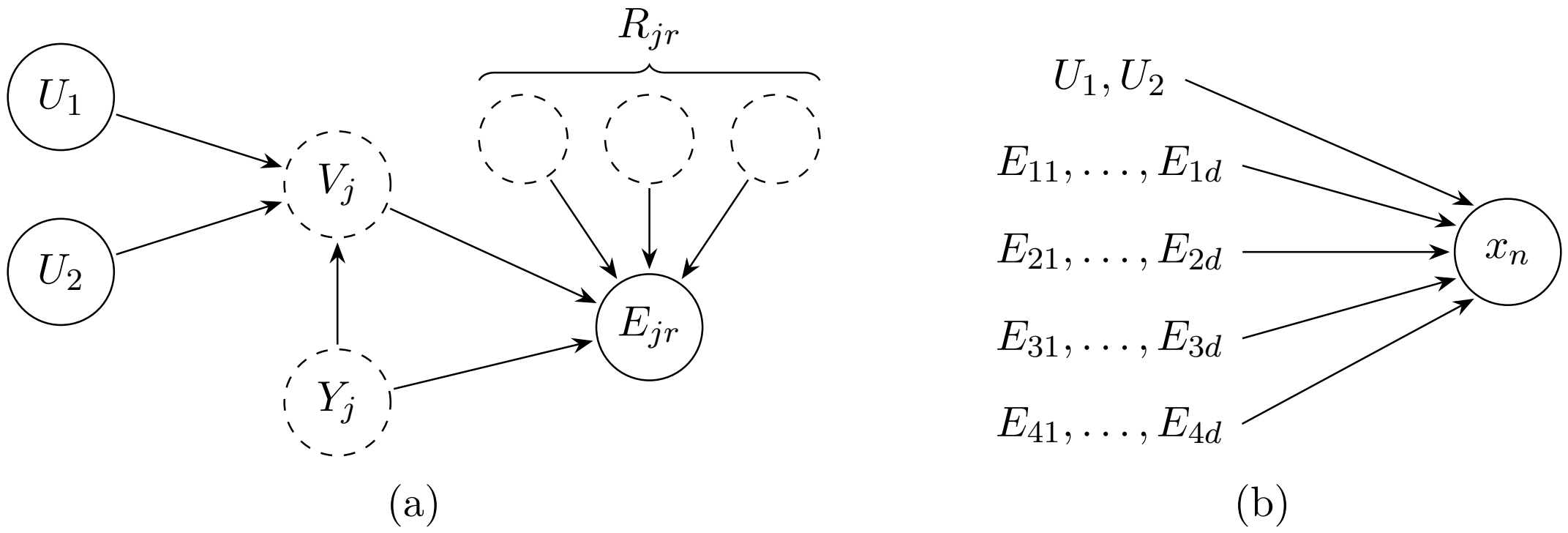
\begin{figure}[htbp]
\centering
\begin{tikzpicture}[
  decision/.style={circle,draw,minimum size=9.6mm,inner sep=1pt},
  link/.style={-{Stealth[length=1.9mm]},shorten >=1pt,shorten <=1pt},
  line width=.48pt]
  \node[decision] (u1) at (0,1.40) {\(U_1\)};
  \node[decision] (u2) at (0,-.18) {\(U_2\)};
  \node[decision,dashed] (v) at (2.50,.61) {\(V_j\)};
  \node[decision,dashed] (y) at (2.50,-1.36) {\(Y_j\)};
  \foreach \k/\x in {1/4.18,2/5.32,3/6.46}
    \node[decision,dashed,minimum size=8mm] (r\k) at (\x,1.02) {};
  \draw[decorate,decoration={brace,amplitude=4pt}]
    (3.78,1.55) -- (6.86,1.55) node[midway,above=4pt] {\(R_{jr}\)};
  \node[decision] (e) at (5.32,-.68) {\(E_{jr}\)};
  \foreach \s/\t in {u1/v,u2/v,y/v,v/e,y/e,r1/e,r2/e,r3/e}
    \draw[link] (\s) -- (\t);
  \node at (3.19,-2.29) {(a)};
  \node (pair) at (9.48,1.57) {\(U_1,U_2\)};
  \foreach \j/\y in {1/.79,2/0,3/-.79,4/-1.57}
    \node (row\j) at (9.48,\y) {\(E_{\j 1},\ldots,E_{\j d}\)};
  \node[decision] (final) at (13.08,0) {\(x_n\)};
  \foreach \s/\angle in {pair/124,row1/152,row2/180,row3/208,row4/236}
    \draw[link] (\s.east) -- (final.\angle);
  \node at (10.86,-2.29) {(b)};
\end{tikzpicture}
\caption{Dashed nodes are hidden from the final customer.}
\label{fig:arm}
\end{figure}

We now form four groups of \(d\) customers each. All four groups share
\(U_1\) and \(U_2\). Each group \(j\) has its own \(Y_j\) and majority
decision \(V_j\). As Figure~\ref{fig:arm}(a) shows, customer \(r\) in group
\(j\) observes \(V_j,Y_j\) and a triple \(R_{jr}\) of new decisions before
choosing \(E_{jr}\). All signals apart from those underlying \(U_1,U_2\)
are independent across groups conditional on quality. The final customer
observes \(U_1,U_2\) and all \(4d\) decisions \(E_{jr}\), as shown in
Figure~\ref{fig:arm}(b).

What does she infer if everyone she observes bought? Given
\(U_1=U_2=1\), we have \(V_j=1\) in every group. Under high quality,
\(Y_j=0\) with probability \(1-w\), in which case all \(d\) customers buy.
Otherwise each
buys with probability \(1-(1/3)^4=80/81\). Under low quality the
corresponding probabilities are \(w\) and \(1-(2/3)^4=65/81\). Conditional
on quality and the two shared purchases, the groups are independent.
The final customer's social odds are therefore
\begin{equation}\label{eq:illustration}
 r_U^2\left(\frac{1-w+w(80/81)^d}
                    {w+(1-w)(65/81)^d}\right)^4.
\end{equation}
As \(d\) increases, these odds approach \(r_U^2/r_Y^4<1\).
For \(d=400\), the two shared purchases alone give odds of \(51.71\).
All \(1{,}602\) purchases together give odds of just \(0.839\), or a
probability of \(0.456\) that quality is high. A long run of purchases in
each group suggests that the less informed customer declined to buy. The
evidence of four such refusals outweighs the two shared purchases. With
odds between \(1/2\) and \(2\), the final customer follows her own signal.

The final customer draws the same inference even if every one of her
predecessors bought the product. Since she observes none of the \(Y_j\),
the purchases she sees can lead her to infer refusals that never occurred.
\FloatBarrier

\section{Network construction}\label{sec:results}

In Section~\ref{sec:example}, one particular pattern of purchases leaves
a customer willing to follow her own signal. To prove sufficiency under
\eqref{eq:condition}, we construct a network in which, after \emph{every}
history, a growing number of agents face a similarly close decision. Later
agents can identify these predecessors before seeing their decisions.

\subsection{A finite network lemma}\label{sec:local}

When the actions a group observes are about equally likely in the two
states, its common belief stays close to the prior. In a given equilibrium,
let \(\Prob_i\) denote probability conditional on \(\theta=i\). For
observations \(y\) and \(h\) of past actions, write
\[
 \rho(y\mid h)=\log\frac{\Prob_1(y\mid h)}{\Prob_0(y\mid h)},
 \qquad \rho(y)=\log\frac{\Prob_1(y)}{\Prob_0(y)}.
\]
Mutual absolute continuity gives every feasible finite history positive
probability in both states. Observing \(y\) alone moves the log odds from
\(z_0=\ell(\pi)\) to \(z_0+\rho(y)\). By \eqref{eq:condition}, there is an
\(\eta>0\) such that
\[
 \Prob\big(z_0+L(s_n)<-\eta\big)>0,\qquad
 \Prob\big(z_0+L(s_n)>\eta\big)>0 .
\]
A social belief is \emph{responsive} if its log odds lie in
\(J=[z_0-\eta,z_0+\eta]\). At any such belief, each action is strictly
optimal with positive probability.

When earlier actions strongly favor state 1, we seek to bring a later
agent's social log odds back into \(J\) so that her decision provides
new information to subsequent agents.

Section~\ref{sec:example} illustrates how a finite network can provide
evidence favoring state 0 after every realization of actions. If either
\(U_1\) or \(U_2\) is 0, that decision alone favors state 0. If both are
1 but some \(E_{jr}\) is 0, at least one customer in \(R_{jr}\) must have
declined to buy. Her decision alone favors state 0. The remaining case
is precisely the unanimous observation in \eqref{eq:illustration}, which
favors state 0 for sufficiently large \(d\). A separate copy with the
roles of the two states reversed provides evidence favoring state 1.

We can go further. In either direction, we can make the change in social
log odds small enough to avoid overshooting \(J\) while keeping its
magnitude bounded away from zero.

To state this result, consider a finite network whose members share an
observation \(y\) of earlier actions. Each member also observes her private
signal and the actions of specified predecessors within the network. For
an outsider who already knows \(y\), observing the decisions of a fixed
subset \(C\) changes her log odds by \(\rho(x_C\mid y)\).
Appendix~\ref{sec:finiteproof} proves the following lemma.

\Needspace{6\baselineskip}
\begin{lemma}\label{lem:block}
There is a finite network of \(M\) agents with the following property.
If all \(M\) agents also observe the same earlier actions \(y\) with
\(z_0+\rho(y)\in J\), then in every equilibrium and for every feasible
profile of their actions, there are subsets \(C^+\) and \(C^-\) of these
agents such that
\begin{equation}\label{eq:subset}
 \frac{\eta}{4}<\rho(x_{C^+}\mid y)<\frac{3\eta}{4},
 \qquad
 -\frac{3\eta}{4}<\rho(x_{C^-}\mid y)<-\frac{\eta}{4}.
\end{equation}
The network is the same for all such observations and equilibria.
\end{lemma}

Lemma~\ref{lem:block} allows us to bring social log odds back into \(J\)
by combining observations from several copies of the finite network.
Suppose that a history \(h\) raises a later agent's social log odds above
\(J\). The agents in the copies observe only a common part \(y\) of
\(h\), with \(z_0+\rho(y)\in J\). Conditional on \(h\) and the state,
the copies are independent, so their contributions to log odds add up.
In each copy, we can find a subset of decisions that lowers the later
agent's log odds by more than \(\eta/4\) and less than \(3\eta/4\).
Taking one such subset at a time, we stop as soon as the log odds fall
to or below \(z_0+\eta\). The lower bound ensures that finitely many
copies suffice. The upper bound prevents the last step from overshooting
\(J\). The same argument applies when social log odds fall below \(J\).

To implement this idea in a deterministic network, we assign a group of
observers to each combination of subsets before play. Each group observes
\(h\) and the decisions in its assigned subsets, so the likelihood ratios
in \eqref{eq:subset} are computed at fixed indices. After every realization,
at least one group has a responsive social belief. Its members who see no
other actions respond to their private signals and supply new information.

\subsection{From a finite network to asymptotic learning}\label{sec:assem}

We partition the agents into stages indexed by \(k=1,2,\ldots\).
Stage \(k\) consists of \(g_k\) groups of equal size. Each group consists
of \(b_k\) disjoint copies of the \(M\)-agent network in Lemma~\ref{lem:block} and
\(m_k\) additional agents who form a sample. Thus, stage \(k\) contains
\(g_k(Mb_k+m_k)\) agents.

All members of a group observe the same set of actions from earlier
stages. Within each copy, agents additionally observe the actions of their
predecessors as specified in Lemma~\ref{lem:block}. Sample members observe no actions
from their own stage.

We call a group \emph{responsive} if its common observation of earlier
actions gives rise to social log odds in \(J\). A responsive group at
stage \(k\) serves two purposes. First, the decisions of the agents in the
\(b_k\) copies ensure that at least one group at stage \(k+1\) is
responsive. Second, the \(m_k\) sample members respond to their private
signals, providing new information from which all agents at stage \(k+2\)
can learn.

We now specify the observation structure across stages. Let \(H_k\)
denote the full history of actions through stage \(k\), with
\(H_0=\varnothing\). Each group at stage \(k+1\) observes \(H_{k-1}\)
and a subset of the decisions made in the \(b_k\) copies of a single
group at stage \(k\). The decisions of the sample members at stage \(k\)
are observed by no one at stage \(k+1\) and first become visible at
stage \(k+2\), when every agent observes \(H_k\).

Stage 1 consists of a single group. For each group at stage \(k\) and
each subset \(C\) of the \(Mb_k\) agents in its copies, including the
empty set, we create a group at stage \(k+1\) whose members observe
\(H_{k-1}\) and \(x_C\). Thus \(g_1=1\) and \(g_{k+1}=2^{Mb_k}g_k\).
All links are fixed before play.

\Needspace{24\baselineskip}
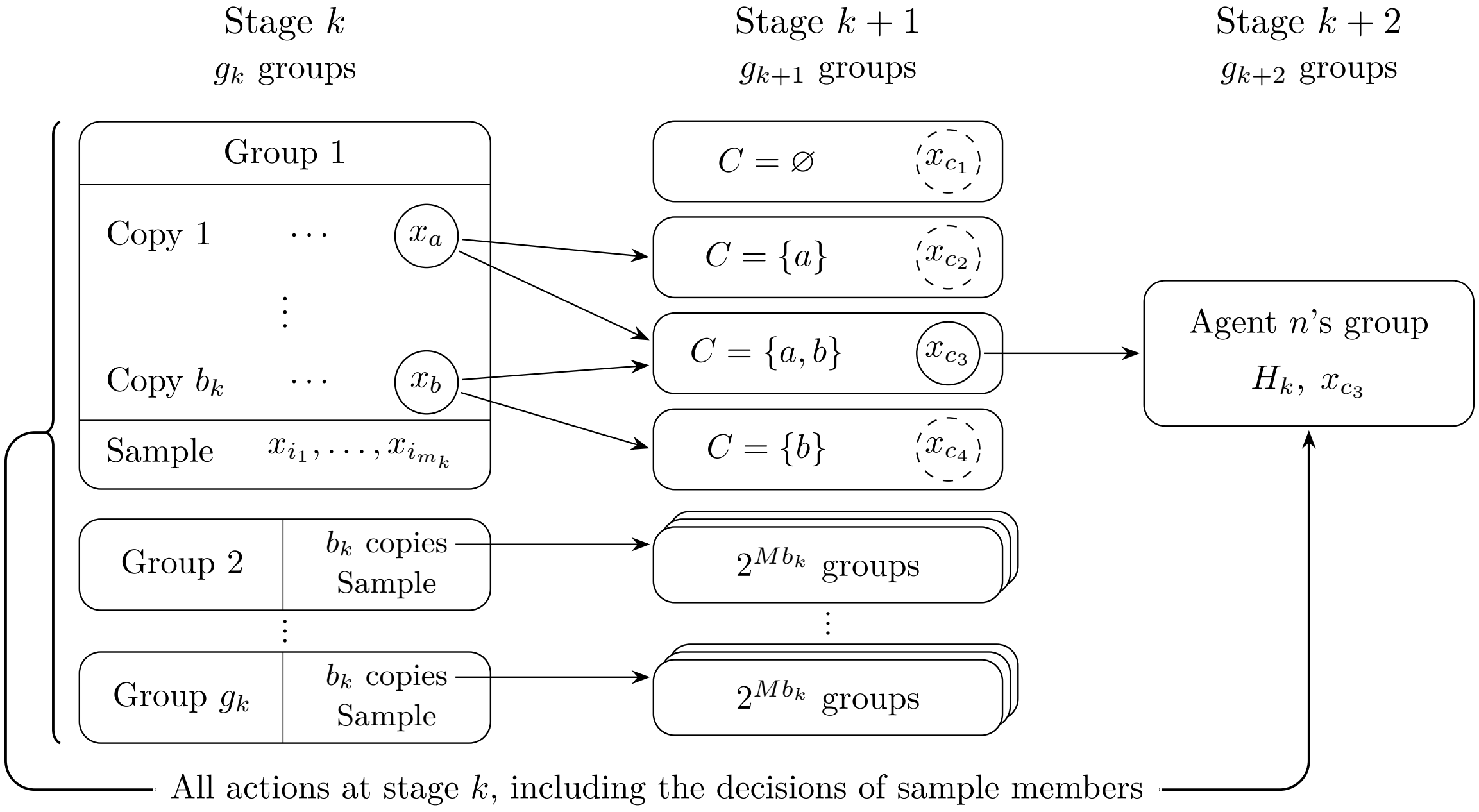
\begin{figure}[!ht]
\centering
\begin{tikzpicture}[
  font=\small,inner sep=1pt,line width=.45pt,
  group/.style={draw,rounded corners=2.2mm},
  action/.style={circle,draw,minimum size=6.5mm,inner sep=0pt},
  link/.style={draw,-{Stealth[length=1.9mm]},shorten >=1pt,shorten <=1pt},
  selected/.style={line width=.72pt},
  compact/.style={font=\footnotesize}]
  \foreach \x/\s in {2.92/k,8.52/{k+1},13.48/{k+2}}{
    \node[font=\normalsize] at (\x,7.65) {Stage \(\s\)};
    \node at (\x,7.13) {\(g_{\s}\) groups};
  }
  \draw[group] (.80,2.85) rectangle (5.04,6.64);
  \node at (2.92,6.30) {Group \(1\)};
  \draw[line width=.30pt] (.80,5.99) -- (5.04,5.99);
  \foreach \i/\id/\y in {1/a/5.46,{b_k}/b/3.95}{
    \node[anchor=west] at (1.03,\y) {Copy \(\i\)};
    \node at (3.17,\y) {\(\cdots\)};
    \node[action] (\id) at (4.38,\y) {\(x_{\id}\)};
  }
  \node at (2.92,4.78) {\(\vdots\)};
  \draw[line width=.30pt] (.80,3.56) -- (5.04,3.56);
  \node[anchor=west] at (1.03,3.22) {Sample};
  \node at (3.71,3.22) {\(x_{i_1},\ldots,x_{i_{m_k}}\)};
  \foreach \j/\y/\obs in {1/6.23/{\varnothing},2/5.24/{\{a\}},
                           3/4.25/{\{a,b\}},4/3.26/{\{b\}}}{
    \node[group,minimum width=36mm,minimum height=8.3mm]
      (g\j) at (8.52,\y) {};
    \node at (7.89,\y) {\(C=\obs\)};
  }
  \foreach \j/\y in {1/6.23,2/5.24,4/3.26}
    \node[action,dashed] at (9.76,\y) {\(x_{c_{\j}}\)};
  \node[action] (c3) at (9.76,4.25) {\(x_{c_3}\)};
  \draw[link] (a) -- (g2.west);
  \draw[link] (a) -- ([yshift=1.2mm]g3.west);
  \draw[link] (b) -- ([yshift=-1.2mm]g3.west);
  \draw[link] (b) -- (g4.west);
  \foreach \j/\y in {2/2.07,{g_k}/.70}{
    \begin{scope}[shift={(0,\y)}]
      \draw[group] (.80,-.47) rectangle (5.04,.47);
      \node at (1.86,0) {Group \(\j\)};
      \draw[line width=.30pt] (2.90,-.47) -- (2.90,.47);
      \node[compact] (copies) at (3.97,.21) {\(b_k\) copies};
      \node[compact] at (3.97,-.21) {Sample};
      \foreach \t in {.16,.08,0}
        \draw[group,fill=white] (6.72+\t,-.39+\t) rectangle (10.32+\t,.39+\t);
      \node at (8.52,0) {\(2^{M b_k}\) groups};
      \draw[link] (copies.east) -- (6.72,.21);
    \end{scope}
  }
  \foreach \x/\y in {2.92/1.385,8.52/1.465}
    \foreach \d in {-.10,0,.10}
      \fill (\x,\y+\d) circle[radius=.49pt];
  \node[group,minimum width=34mm,minimum height=15mm] (last) at (13.48,4.25) {};
  \node at (13.48,4.55) {Agent \(n\)'s group};
  \node at (13.48,3.96) {\(H_k,\;x_{c_3}\)};
  \draw[link] (c3) -- (last.west);
  \draw[selected,decorate,decoration={brace,amplitude=4pt}]
     (.60,.23) -- (.60,6.64);
  \draw[link,selected,rounded corners=3mm,shorten <=0pt]
     (.46,3.435) -- (.04,3.435) -- (.04,-.25) --
     node[midway,fill=white,inner xsep=5pt]
     {All actions at stage \(k\), including the decisions of sample members}
     (13.48,-.25) -- (last.south);
\end{tikzpicture}
\caption{At stage \(k+1\), each group observes \(H_{k-1}\) and \(x_C\).
At stage \(k+2\), everyone observes \(H_k\), including all sample decisions
from stage \(k\). Dashed circles mark actions hidden from \(n\).}
\label{fig:stages}
\end{figure}

Figure~\ref{fig:stages} shows four of the \(2^{M b_k}\) groups at stage
\(k+1\) corresponding to group~1 at stage \(k\). The group containing
\(c_3\), for example, is assigned \(C=\{a,b\}\) and thus observes \(x_a\)
and \(x_b\) from two different copies in group~1. No group at \(k+1\)
observes the sample decisions \(x_{i_1},\ldots,x_{i_{m_k}}\). At stage
\(k+2\), agent \(n\)'s group observes only \(x_{c_3}\) from stage \(k+1\)
and every action from stage \(k\), including the sample decisions of all
\(g_k\) groups.

We now show by induction that after every feasible history through
stage \(k-1\), at least one group at stage \(k\) is responsive. The
single group at stage 1 is responsive because its common observation
is empty and \(z_0\in J\).

Suppose that a group at stage \(k\) is responsive after \(H_{k-1}=h\).
Let \(y\) be the part of \(h\) that its members observe. Their common
log odds \(z_0+\rho(y)\) lie in \(J\). Agents at stage \(k+1\), however,
observe all of \(h\). The log odds \(z_0+\rho(h)\) implied by the full
history may lie far outside \(J\).

To bring these log odds back into \(J\), we need sufficiently many
copies in the responsive group. Let \(n_k\) be the number of agents
who have acted by the end of stage \(k\), with \(n_0=0\). Every
feasible history \(H_{k-1}=h\) satisfies
\begin{equation}\label{eq:hist}
 |\rho(h)|\le\Lambda n_{k-1}.
\end{equation}
Indeed, the joint likelihood ratio of the first \(n_{k-1}\) private
signals and randomizations lies between \(e^{-\Lambda n_{k-1}}\) and
\(e^{\Lambda n_{k-1}}\). Integrating over the event that generates \(h\)
preserves both bounds.

By Lemma~\ref{lem:block}, each copy in a responsive group can shift log
odds by more than \(\eta/4\) in either direction. We choose \(b_k\)
sufficiently large so that the copies in the group can together offset
the evidence in any feasible history \(H_{k-1}=h\). Specifically, we set
\begin{equation}\label{eq:sizes}
 b_k=1+\left\lceil\frac{4\Lambda n_{k-1}}{\eta}\right\rceil .
\end{equation}
Since agents at stage \(k+1\) do not observe the sample decisions at
stage \(k\), the number of copies needed at stage \(k\) does not depend
on \(m_k\).

Consider the \(b_k\) copies in the responsive group. For any collection of
subsets \(C_i\), one from each copy \(i\), a group at stage \(k+1\) observes
\(h\) and the actions of \(C=\bigcup_{i=1}^{b_k}C_i\). Conditional on
\(h\) and the state, the copies are independent, and their members'
decisions depend on \(h\) only through \(y\). The observing group's
common log odds are therefore
\begin{equation}\label{eq:sum}
 z_0+\rho(h)+\sum_{i=1}^{b_k}\rho(x_{C_i}\mid y).
\end{equation}

Fix any realization of the actions at stage \(k\). If \(z_0+\rho(h)\)
lies in \(J\), we can take every \(C_i\) to be empty. Suppose instead
that \(z_0+\rho(h)\) lies above \(J\). By Lemma~\ref{lem:block}, each
copy contains a subset whose actions lower log odds by more than
\(\eta/4\) and less than \(3\eta/4\). Take one such subset from each
successive copy until the log odds first fall to or below \(z_0+\eta\).
We have enough copies because \eqref{eq:hist} and \eqref{eq:sizes} give
\[
 b_k\eta/4>\Lambda n_{k-1}\ge |\rho(h)|.
\]
The last step is smaller than \(3\eta/4\), so the log odds are still
above \(z_0+\eta/4\) and hence lie in \(J\). Take the empty subset in
all remaining copies. If the initial log odds lie below \(J\), the same
argument applies with positive steps. The group at stage \(k+1\)
assigned to the resulting subset \(C\) therefore has common log odds
in \(J\). Since the network assigns a group to every possible subset
before play, this completes the induction for every equilibrium.

Consider an agent at stage \(k+2\). She observes \(H_k\), but
\(H_{k-1}\) alone tells her which groups at stage \(k\) are responsive.
She can therefore identify an informative sample without using any of
the decisions in that sample. Fix an ordering of the groups and consider the
sample of the first responsive group.

Conditional on \(H_{k-1}=h\) and the state, the \(m_k\) sample members
act independently because each acts on the basis of the common
observation and her own private signal alone. Let \(\bar x_k\) be the fraction
of sample members who choose 1, and let \(\mu_i(h)\) denote its conditional
mean in state \(i\). Since the group is responsive, Lemma~\ref{lem:raw}
gives \(\mu_1(h)-\mu_0(h)\ge\eps>0\) uniformly over histories and
equilibria, even when sample members break ties differently.

The agent could choose 1 if \(\bar x_k\) exceeds
\((\mu_1(h)+\mu_0(h))/2\) and 0 otherwise. In either state, an error
requires a one-sided deviation of at least \(\eps/2\) from the
conditional mean. Hoeffding's inequality bounds the conditional error
probability by \(\exp(-\eps^2m_k/2)\). Every agent at stage \(k+2\)
can use this rule. Averaging over histories and states and applying
optimality gives, for every agent \(n\) at stage \(k+2\),
\begin{equation}\label{eq:risk}
 \sup_{\sigma\in\Sigma}\Psig(x_n\ne\theta)
                     \le \exp(-\eps^2m_k/2).
\end{equation}
To make the bound in \eqref{eq:risk} converge to zero, it suffices to
choose the sample sizes \(m_k\) \mbox{so that \(m_k\to\infty\)}.

\Needspace{6\baselineskip}
The bound in \eqref{eq:risk} applies even to the sample members. This
may seem surprising because, after every history, at least one group
is responsive, and its sample members must therefore respond to their
private signals. The key is that the identity of the responsive group
can vary with the history.

Let \(D_g\) be the event that group \(g\) at stage \(k+2\) is responsive.
On \(D_g\), the posterior log odds of a sample member in group \(g\)
have magnitude at most \(B=\max_{z\in J}|z|+\Lambda\). Her posterior
probability of error is therefore at least \(1/(1+e^B)\). Since she
observes whether \(D_g\) occurs, her unconditional probability of error
is at least \(\Psig(D_g)/(1+e^B)\). By \eqref{eq:risk} and the induction,
\[
 \max_g\Psig(D_g)\le (1+e^B)e^{-\eps^2m_k/2},
 \qquad
 \Psig\left(\bigcup_g D_g\right)=1 ,
\]
where both expressions range over the groups at stage \(k+2\).
Thus, some group is responsive after every history, even as the
probability that any particular group is responsive tends to zero.

Since each stage contains finitely many agents, \eqref{eq:risk} implies
that the probability of error converges to zero as \(n\to\infty\),
uniformly over equilibria. This proves Theorem~\ref{thm:main}.

\Needspace{10\baselineskip}
The error bound in \eqref{eq:risk} falls exponentially with the sample
size \(m_k\). A larger sample also increases the number of agents who
act before the sample becomes visible. To express the rate of learning
in terms of the agent's index \(n\), we must account for both effects.

\begin{proposition}\label{prop:rate}
Under condition~\eqref{eq:condition}, there exists a deterministic network such that,
for every \(0<\alpha<1\),
\begin{equation}\label{eq:rate}
 \sup_{\sigma\in\Sigma}\Psig(x_n\ne\theta)
     =o\!\left(\exp\big\{-(\log n)^\alpha\big\}\right).
\end{equation}
\end{proposition}

On this network the error probability falls faster than any inverse
power of \(\log n\). Appendix~\ref{app:rate} gives the sample sizes and the proof.

\section{A common network for different signal structures}\label{sec:universal}

The number of copies in \eqref{eq:sizes} depends on the strength of
private signals through \(\Lambda\) and \(\eta\). Can we construct the
network independently of the signal structure and still guarantee
asymptotic learning? Even with equally likely states, no single network
works for all bounded signals. Agents continue to know the true signal
structure when they act.

\Needspace{5\baselineskip}
\begin{proposition}\label{prop:universal}
For every deterministic network there is an informative binary signal
structure with bounded private beliefs for which, at \(\pi=1/2\), asymptotic
learning fails in every equilibrium.
\end{proposition}

The obstacle arises at the start of the learning process. Only finitely
many agents can observe no predecessors if all agents are to learn. For
any fixed number of such agents, sufficiently accurate signals with
asymmetric errors make their unanimous mistakes decisive for everyone
else.

\begin{proof}
An agent with \(B(n)=\varnothing\) is a \emph{root}. For
\(0<\delta\le1/4\), let the binary signal have error probabilities
\[
 \Prob_0(s_n=1)=\delta^2,\qquad
 \Prob_1(s_n=0)=\delta .
\]
For small \(\delta\), a signal of 1 multiplies the odds of state 1 by
about \(1/\delta^2\), while a signal of 0 divides them by about
\(1/\delta\). With finitely many roots, this asymmetry makes unanimous
ones decisive even against a private signal of 0.

Each root strictly prefers to follow her signal. With infinitely many
roots, the probability of error along that subsequence is
\((\delta+\delta^2)/2\) for every \(\delta\). If the number of roots is
finite, say \(R\ge1\), we choose \(0<\delta\le1/(R+3)\).

In any equilibrium, every agent satisfies
\begin{equation}\label{eq:false}
                       \Prob_0(x_n=1)\le3\delta^2 .
\end{equation}
For a root this probability is \(\delta^2\). An agent observing a root can
choose 1 if either the root's action or her own signal is 1, and 0
otherwise. This rule has ex ante error
\[
 \tfrac12\big[1-(1-\delta^2)^2\big]+\tfrac12\delta^2
 <\tfrac32\delta^2 .
\]
Every other nonroot can imitate an observed nonroot. By induction and
optimality, the ex ante probability of error is at most \(3\delta^2/2\) for
every nonroot. Under the symmetric prior this implies \eqref{eq:false}.

On the event \(\mathcal F\) that all roots choose 1, we claim that everyone
chooses 1. This event has probabilities \(\Prob_1(\mathcal F)=(1-\delta)^R\)
and \(\Prob_0(\mathcal F)=\delta^{2R}>0\). Suppose the claim holds for all
predecessors of a nonroot \(n\). Agent \(n\) then observes unanimity on
\(\mathcal F\). That is, the event \(E_n\) that everyone in \(B(n)\)
chooses 1 contains \(\mathcal F\) up to null events, even if some roots
act after \(n\). Applying \eqref{eq:false} to any member of \(B(n)\) gives
\(\Prob_0(E_n)\le3\delta^2\). Hence
\[
 \frac{\Prob_1(E_n)}{\Prob_0(E_n)}
 \ge \frac{1-R\delta}{3\delta^2}
 \ge \frac1\delta
 > \frac{1-\delta^2}{\delta}.
\]
Even a private signal of 0, which multiplies these odds by
\(\delta/(1-\delta^2)\), leaves 1 strictly optimal. This proves the claim.
In state 0 everyone errs on \(\mathcal F\), so
\(\Psig(x_n\ne\theta)\ge\delta^{2R}/2\) for all \(n\).
\end{proof}

Thus learning in this family requires more than \(1/\delta-3\) roots.
As the signals become nearly perfect, this lower bound diverges. The
inference in Section~\ref{sec:example} then breaks down for any fixed
finite number of roots. For sufficiently small \(\delta\), every nonempty
observation of unanimous ones is decisive for state 1.

The construction in Section~\ref{sec:results} works for an entire class of
signal structures when the designer knows common bounds on the strength
and frequency of private evidence.

\Needspace{7\baselineskip}
\begin{proposition}\label{prop:uniform}
For a given prior and constants \(\bar\Lambda,\eta,c>0\), consider all
signal structures satisfying \(|L(s_n)|\le\bar\Lambda\) almost surely and,
in each state \(i\),
\begin{equation}\label{eq:tails}
 \Prob_i\big(z_0+L(s_n)<-\eta\big)\ge c,\qquad
 \Prob_i\big(z_0+L(s_n)>\eta\big)\ge c .
\end{equation}
There exists a deterministic network depending only on the prior and these
constants such that, for every \(0<\alpha<1\), \eqref{eq:rate} holds
uniformly over this class and all equilibria.
\end{proposition}

At any social log odds in \(J\), these bounds give a minimum probability
of each strict choice and a lower bound on the information it conveys.
This suffices to fix all group sizes in advance. Appendix~\ref{app:uniform}
gives the proof and extends the result to signals whose distributions vary
across agents.

For the binary family used to prove Proposition~\ref{prop:universal},
a common network exists precisely when the admissible values of \(\delta\)
are bounded away from zero. Indeed, if \(\delta\in[\delta_*,1/4]\) for some \(\delta_*>0\), the
two values of \(|L(s_n)|\) are
\[
 \log\frac{1-\delta^2}{\delta}
 \quad\text{and}\quad
 \log\frac{1-\delta}{\delta^2}.
\]
Both exceed \(\log 2\) and are bounded by \(2\log(1/\delta_*)\). Each signal
occurs with probability at least \(\delta_*^2\) in each state.
Proposition~\ref{prop:uniform} applies with these bounds. If the admissible
values approach zero, the lower bound on the number of roots rules out a
common network.

\section{Conclusion}\label{sec:conclusion}

With bounded private signals, an agent whose decision depends on her
private signal faces a probability of error bounded away from zero.
Asymptotic learning therefore requires that the probability of facing
such a decision converge to zero. Yet society must continue to acquire
new private information for learning to occur.

Our construction reconciles these two requirements. Although the
observation network is fixed in advance, the history of actions
determines which agents supply new information. Even when all predecessors
have chosen the same action, observing a subset of their decisions can
provide evidence against that action. By assigning different subsets of
predecessors to different groups, we ensure that at least one group is
responsive after every history.

Later agents can identify a growing sample of informative predecessors
before observing their decisions. The identity of these predecessors
varies with the history. Thus, the number of agents supplying new
information grows without bound even as the probability that any
particular agent supplies it converges to zero. This is how the agents
who supply new information can themselves learn.

We show that a deterministic network can sustain this process in every
Bayesian equilibrium under the same condition that ensures that private
information enters the very first decision.

\clearpage
\appendix
\setlength{\abovedisplayskip}{9pt plus 2pt minus 4pt}
\setlength{\belowdisplayskip}{\abovedisplayskip}
\section{Proof of Lemma~\ref{lem:block}}\label{sec:finiteproof}

Lemma~\ref{lem:block} asks for two subsets of actions after every feasible
realization. One must raise log odds and the other must lower them, each
by more than \(\eta/4\) and less than \(3\eta/4\). The proof separates
the direction of the change from its size.

Lemma~\ref{lem:raw} shows that an agent who sees only the common
observation and her private signal reveals a minimum amount of information.
Lemma~\ref{lem:ballots} uses the decisions of these first movers to
construct decisions of different precisions. With these decisions,
Lemma~\ref{lem:opposite} extends the argument from
Section~\ref{sec:example} to find evidence favoring either state, even
under unanimity. This gives us control over the direction.

To control the size, Lemma~\ref{lem:increment} uses first movers in a
different way. It gives two observations that differ by one decision and
move log odds by slightly different amounts. By switching between them
in independent copies, we can reach both intervals in \eqref{eq:subset}.
The diagram also shows the second use of Lemma~\ref{lem:raw} in
Section~\ref{sec:assem}, where the sample decisions allow later agents
to learn.

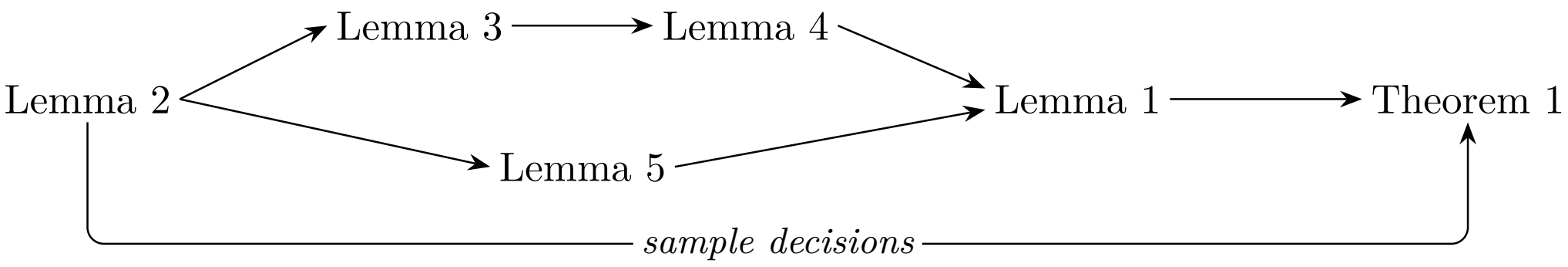
\begin{center}
\hypersetup{hidelinks}
\begin{tikzpicture}[
  every node/.style={font=\small,inner sep=2pt},
  link/.style={-{Stealth[length=1.9mm]},line width=.48pt,draw}]
  \node (raw) at (0,0) {Lemma~\ref{lem:raw}};
  \node (ballots) at (2.85,.63) {Lemma~\ref{lem:ballots}};
  \node (opposite) at (5.65,.63) {Lemma~\ref{lem:opposite}};
  \node (inc) at (4.25,-.58) {Lemma~\ref{lem:increment}};
  \node (block) at (8.50,0) {Lemma~\ref{lem:block}};
  \node (main) at (11.85,0) {Theorem~\ref{thm:main}};
  \draw[link] (raw.east) -- (ballots.west);
  \draw[link] (ballots.east) -- (opposite.west);
  \draw[link] (opposite.east) -- ([yshift=2.6pt]block.west);
  \draw[link] (raw.east) -- (inc.west);
  \draw[link] (inc.east) -- ([yshift=-2.6pt]block.west);
  \draw[link] (block.east) -- (main.west);
  \draw[link,rounded corners=4pt] (raw.south) -- (0,-1.24)
    -- node[fill=white,font=\footnotesize\itshape] {sample decisions}
    (11.85,-1.24) -- (main.south);
\end{tikzpicture}
\end{center}

Throughout this appendix the common observation is \(y\), with
\(z=z_0+\rho(y)\in J\) and \(z_*=\max_{z'\in J}|z'|\). All probabilities
and likelihood ratios condition on \(y\). Each agent observes \(y\), her
own signal, and the local actions specified below. Groups with disjoint
sets of private signals and no links between them are independent
conditional on the state.

\subsection{The precision of decisions}\label{app:ballots}

In the purchasing example, each customer who saw no predecessors supplied
one signal of known precision. Here a \emph{first mover} observes only
\(y\) and her private signal. How much her decision reveals can depend on
\(y\) and on how she breaks ties, but it is bounded away from zero.

\Needspace{6\baselineskip}
\begin{lemma}\label{lem:raw}
For a first mover's action \(x\), let
\[
 u_i=\Prob_i(x=1),\qquad
 \lambda^+=\log\frac{u_1}{u_0},\qquad
 \lambda^-=\log\frac{1-u_0}{1-u_1}.
\]
There are constants \(\eps,\lambda>0\), independent of \(z\in J\) and the
best response chosen, such that
\[
 \eps\le u_i\le1-\eps,\qquad u_1-u_0\ge\eps,\qquad
 \lambda\le\lambda^+,\lambda^-\le\Lambda .
\]
\end{lemma}

\begin{proof}
Write \(L=L(s_n)\) and let
\[
 A_-=\{L<-z_0-\eta\},\qquad A_+=\{L>-z_0+\eta\}.
\]
Throughout \(J\), the first event forces action 0 and the second forces
action 1. Both have positive probability in each state. Thus
\(\Prob_i(A_+)\le u_i\le 1-\Prob_i(A_-)\) uniformly over tie rules.

For the second bound, recall that \(e^L=(dF_1/dF_0)(s_n)\). Given the
signal, the distribution of \(x\) is the same in both states, even if
the agent randomizes at a tie. Hence
\[
 u_1=\E_1[x]=\E_0[e^L x],\qquad
 \E_0[e^L]=\int\frac{dF_1}{dF_0}\,dF_0=1.
\]
It follows that
\[
 u_1-u_0=\E_0[e^L x]-\E_0[x]
         =\E_0[e^L x]-\E_0[e^L]\E_0[x]
         =\cov_0(e^L,x).
\]
Let \((\widetilde L,\widetilde x)\) be an independent copy of \((L,x)\)
under state 0. Expanding the product below, each cross term has
expectation \(\E_0[e^L]\E_0[x]\) by independence. Hence
\begin{equation}\label{eq:cov}
 u_1-u_0=\tfrac12\E_0\big[(e^L-e^{\widetilde L})(x-\widetilde x)\big].
\end{equation}
If \(x=0\) and \(\widetilde x=1\), then \(L\le-z\le\widetilde L\), and the
reverse ordering holds when the actions are reversed. The product is
therefore nonnegative, even when ties depend on the full signal and private
randomization. Keeping only pairs in opposite tails, in either order,
gives
\[
 u_1-u_0\ge \Prob_0(A_-)\Prob_0(A_+)
    \big(e^{-z_0+\eta}-e^{-z_0-\eta}\big)>0 .
\]
Choose \(\eps>0\) small enough for this bound and the two tail bounds.

Finally, \(u_1/u_0=1+(u_1-u_0)/u_0\ge1+\eps\), and the same calculation
gives \((1-u_0)/(1-u_1)\ge1+\eps\). Thus we may take
\(\lambda=\log(1+\eps)\). For either action \(a\),
\[
 \frac{\Prob_1(x=a)}{\Prob_0(x=a)}
   =\E_0[e^L\mid x=a]\in[e^{-\Lambda},e^\Lambda],
\]
which gives both upper bounds.
\end{proof}

In Section~\ref{sec:example}, a purchase by a customer who saw ten
predecessors was stronger evidence than a purchase by one who saw two.
Here we want to choose how much a decision reveals by varying the number
of first movers the agent observes.

Take a list of \(N\) first movers. For each \(m=1,\ldots,N\), a different
agent observes the first \(m\) actions on this same list, in addition to
\(y\) and her own signal. Denote her decision by \(A_m\). For \(a=0,1\),
write
\[
 w_m(a)=\log\frac{\Prob_1(A_m=a)}{\Prob_0(A_m=a)}
\]
for the change in log odds from observing \(A_m=a\) given \(y\).

\Needspace{9\baselineskip}
\begin{lemma}\label{lem:ballots}
For any sufficiently large target \(D\), a long enough list guarantees
an observer whose decision raises log odds by about \(D\) if she chooses
1 and lowers them by about \(D\) if she chooses 0. We can fix a constant
\(c>0\) and a list length \(N(D)=O(D)\) so that, for every \(y\) with
\(z\in J\) and all tie rules, some \(m\le N(D)\) satisfies both bounds
\[
 |w_m(1)-D|\le c\sqrt D,\qquad |w_m(0)+D|\le c\sqrt D .
\]
Before the first movers act, one can identify such an \(m\) from their
action probabilities conditional on each state.
\end{lemma}

\begin{proof}
Let \(e_0=\Prob_0(A_m=1)\) and \(e_1=\Prob_1(A_m=0)\) be observer
\(m\)'s error probabilities. Then
\begin{equation}\label{eq:weights}
 w_m(1)=\log\frac{1-e_1}{e_0},\qquad
 -w_m(0)=\log\frac{1-e_0}{e_1}.
\end{equation}
An upper bound on each error still allows either weight to be much
larger than \(D\) in magnitude. We need both upper and lower bounds.
We show that a single quantity \(\mathcal C_m\) approximates both
\(-\log e_0\) and \(-\log e_1\) to within \(O(\sqrt m)\).

\medskip
\noindent\emph{Step 1. Choose the number of first movers.}\quad
Let \(\rho_i\) be the log likelihood ratio of first mover \(i\)'s action
and \(T_m=\sum_{i=1}^m\rho_i\). Conditional independence gives
\[
 Z_m(\xi)=\E_0[e^{\xi T_m}]=\prod_{i=1}^m \E_0[e^{\xi\rho_i}],
 \qquad
 \mathcal C_m=-\log\min_{0\le\xi\le1}Z_m(\xi).
\]
Here \(\mathcal C_m\) is the Chernoff information, with \(\mathcal C_0=0\).
Writing \(u_{ji}\) for the probability that first mover \(i\) chooses 1
in state \(j\), we have
\[
 \E_0[e^{\rho_i/2}]=
 \sqrt{u_{0i}u_{1i}}+\sqrt{(1-u_{0i})(1-u_{1i})}.
\]
This is the inner product of two distinct unit vectors. It is uniformly
below one, say at most \(e^{-c_0}\), because the pairs allowed by
Lemma~\ref{lem:raw} lie in a compact set separated from \(u_{0i}=u_{1i}\).
Thus \(Z_m(1/2)\le e^{-c_0m}\).

For any \(\xi\in[0,1]\), boundedness gives the lower bound and concavity
of \(x^\xi\) gives the upper bound in
\[
 e^{-\Lambda}\le \E_0[e^{\xi\rho_i}]
 \le \big(\E_0[e^{\rho_i}]\big)^\xi=1 .
\]
Consequently \(e^{-\Lambda}Z_{m-1}(\xi)\le Z_m(\xi)\le Z_{m-1}(\xi)\).
Taking minima and then negative logarithms gives, together with the
bound at \(1/2\),
\begin{equation}\label{eq:chern}
 \mathcal C_m\ge c_0m,\qquad
 0\le\mathcal C_m-\mathcal C_{m-1}\le\Lambda .
\end{equation}
Set \(N(D)=\lceil D/c_0\rceil\) and choose the first \(m\) with
\(\mathcal C_m\ge D\). The first bound guarantees a crossing and the
second limits the overshoot, so
\[
 D/\Lambda\le m\le N(D),\qquad
 D\le\mathcal C_m\le D+\Lambda .
\]
Only the conditional action probabilities enter this choice.

\medskip
\noindent\emph{Step 2. Center the evidence under a new probability law.}\quad
The observer chooses according to the sign of \(z+T_m+L\), where \(L\)
is her private log likelihood ratio. Her threshold for \(T_m\) lies in
\([-B,B]\), where \(B=z_*+\Lambda\). To study both tails of \(T_m\)
near this interval, we construct a probability law under which \(T_m\)
has mean zero.

Let \(\xi\) minimize \(Z_m\). Since \(Z_m(0)=Z_m(1)=1\) and
\(Z_m(1/2)<1\), the minimum is interior. On the first \(m\) actions set
\[
 \frac{dQ}{d\Prob_0}
 =\frac{e^{\xi T_m}}{Z_m(\xi)}
 =\prod_{i=1}^m\frac{e^{\xi\rho_i}}{\E_0[e^{\xi\rho_i}]} .
\]
Dividing by \(Z_m(\xi)\) makes the density integrate to one. Its
factorization shows that the actions remain independent under \(Q\).
The first-order condition for \(\xi\) gives
\[
 \E_Q T_m=\frac{\E_0[T_m e^{\xi T_m}]}{Z_m(\xi)}
          =\frac{Z_m'(\xi)}{Z_m(\xi)}=0 .
\]

\medskip
\noindent\emph{Step 3. Find events on both sides of the threshold.}\quad
Under \(Q\), each action of each first mover has probability at least
\(\eps e^{-\Lambda}\) by the product formula. If the probability of
action 1 is \(q_i\) under \(Q\), the variance of \(\rho_i\) is
\(q_i(1-q_i)(\lambda_i^++\lambda_i^-)^2\). Since the two magnitudes
lie in \([\lambda,\Lambda]\), this variance is bounded above and away from
zero. Hence, for uniform positive constants \(c_2,\kappa_2,\kappa_4\),
\begin{equation}\label{eq:moments}
 c_2m\le\E_Q T_m^2\le\kappa_2m,\qquad
 \E_Q T_m^4\le\kappa_4m^2 .
\end{equation}
Indeed, with \(X_i=\rho_i-\E_Q\rho_i\), we have
\(\sum_i X_i=T_m\) because \(\E_Q T_m=0\). Independence and centering give
\[
 \E_Q T_m^4=\sum_i\E_Q X_i^4
     +6\sum_{i<j}\E_Q X_i^2\,\E_Q X_j^2 .
\]
Each term is bounded since \(|X_i|\le2\Lambda\).

To see why both signs must occur with appreciable probability, apply
H\"older's inequality to \(|T_m|^{2/3}|T_m|^{4/3}\). This gives
\(\E_Q T_m^2\le(\E_Q|T_m|)^{2/3}(\E_Q T_m^4)^{1/3}\). Rearranging and
using \eqref{eq:moments}, we obtain
\[
 \E_Q|T_m|\ge
 \frac{(\E_Q T_m^2)^{3/2}}{(\E_Q T_m^4)^{1/2}}\ge c_1\sqrt m
\]
for some \(c_1>0\). Since \(T_m\) has mean zero, its positive and negative
parts have equal expectations, each at least \(c_1\sqrt m/2\).
For either part \(R\), split its expectation at \(a\sqrt m\) and
\(b\sqrt m\), where \(0<a<b\). Above \(b\sqrt m\), use
\(R\le R^2/(b\sqrt m)\) to obtain
\[
 \E_Q R\le a\sqrt m
  +b\sqrt m\,Q\{a\sqrt m\le R\le b\sqrt m\}
  +\frac{\kappa_2\sqrt m}{b}.
\]
Choose \(a\) small and \(b\) large so that \(a+\kappa_2/b\le c_1/4\).
Thus, for \emph{each} sign,
\[
 Q\{a\sqrt m\le\pm T_m\le b\sqrt m\}\ge c_1/(4b).
\]

\Needspace{7\baselineskip}
\medskip
\noindent\emph{Step 4. Return to the two states.}\quad
Use \(d\Prob_1/d\Prob_0=e^{T_m}\) and \(Z_m(\xi)=e^{-\mathcal C_m}\)
to invert the change of measure on the first \(m\) actions. We get
\[
 \frac{d\Prob_0}{dQ}=e^{-\mathcal C_m-\xi T_m},\qquad
 \frac{d\Prob_1}{dQ}=e^{-\mathcal C_m+(1-\xi)T_m}.
\]
For large \(D\), \(a\sqrt m>B\). In state 0 the positive band in Step~3
forces an error, whereas any error requires \(T_m\ge-B\). Hence
\begin{align*}
 e_0&\ge\Prob_0\{a\sqrt m\le T_m\le b\sqrt m\}
       \ge \frac{c_1}{4b}e^{-\mathcal C_m-b\sqrt m},\\
 e_0&\le\Prob_0\{T_m\ge-B\}\le e^{-\mathcal C_m+B}.
\end{align*}
In state 1 the negative band forces an error and any error requires
\(T_m\le B\). Integrating the second density over these two events gives
the same lower and upper bounds for \(e_1\). These comparisons hold
whatever the observer's private signal or tie rule.

Thus for \(j=0,1\),
\[
 -\log e_j=\mathcal C_m+O(\sqrt m)=D+O(\sqrt D)
\]
by Step~1. Both errors vanish, so \(\log(1-e_j)=o(1)\). Substitution
in \eqref{eq:weights} gives
\[
 w_m(1)=D+O(\sqrt D),\qquad -w_m(0)=D+O(\sqrt D).
\]
All bounds are uniform over \(y\) with \(z\in J\) and over tie rules,
so the same constant \(c\) works for both actions.
\end{proof}

\subsection{The direction of belief changes}\label{sec:unanimity}

Lemma~\ref{lem:ballots} lets us reproduce the difference in precision
between \(U_1,U_2\) and \(Y_j\) in Figure~\ref{fig:arm}(a). Once again, a
majority decision of 1 is stronger evidence for state 1 when the less
informed agent dissents. Unanimous decisions by later agents can then
reveal that dissent.

\Needspace{6\baselineskip}
\begin{lemma}\label{lem:opposite}
For some finite network and constants \(0<w_0\le W<\infty\), every feasible
action profile admits two subsets of agents whose actions have log
likelihood ratios in \([-W,-w_0]\) and \([w_0,W]\), respectively. The
network and the bounds are uniform over \(z\in J\) and tie rules.
\end{lemma}

\begin{proof}
We construct a subset favoring state 0 even when every agent chooses 1.
The key is to make a group of unanimous decisions more likely when an
earlier agent chose 0. Repeating the group then amplifies the evidence
of this hidden dissent.

\medskip
\noindent\emph{Step 1. Construct the majority decision in
Figure~\ref{fig:arm}(a).}\quad
Apply Lemma~\ref{lem:ballots} to two disjoint lists of first movers with
target \(D\). Call the resulting decisions \(U_1,U_2\). All \(b\) groups
use these same two decisions. In each group \(j\), a separate list with
target \(D/4\) supplies a decision \(Y_j\). The lists are disjoint, so
\(U_1,U_2,Y_1,\ldots,Y_b\) are independent conditional on the state.

Why choose \(D/4\)? As Step~2 shows, dissent by \(Y_j\) can reveal a
second favorable decision worth about \(D\) in log odds. With a target
of \(\gamma D\), the contribution of \(Y_j\) itself falls from about
\(\gamma D\) to \(-\gamma D\). The gain outweighs this loss of about
\(2\gamma D\) for any fixed \(0<\gamma<1/2\) and sufficiently large \(D\).

Each list has an observer for every candidate length. For every resulting
triple in group \(j\), a further agent observes the three decisions. The
conditional laws select the lengths before the first movers act. Write
\(V_j\) for the decision at the selected triple. If \(U_1,U_2\) agree,
the magnitude of their combined evidence is \(2D+O(\sqrt D)\), which
outweighs the \(D/4+O(\sqrt D)\) from \(Y_j\). If they disagree, their
contributions cancel up to \(O(\sqrt D)\), so \(Y_j\) is decisive.
In either case the majority's margin exceeds \(z_*+\Lambda\) for large
\(D\). Thus \(V_j\) equals the majority for every private signal.

\medskip
\noindent\emph{Step 2. Compare agreement and dissent.}\quad
A later agent sees \(V_j,Y_j\) but neither \(U_i\). We want her to
choose 1 after \((1,0)\) even when further evidence would make her
choose 0 after \((1,1)\). A gap greater than \(3\Lambda\) lets us allow
\(2\Lambda\) for the two extremes of her private signal and \(\Lambda\)
for the last first mover we add in Step~3.

Within a group, let \(z_{va}\) be the social log odds after \(V=v,Y=a\)
in addition to \(y\), omitting the index \(j\). The log likelihood ratio
of \(U_i=1\) is \(a_i\), and the magnitudes for \(Y=1,0\) are \(d_+,d_-\),
respectively. Given \(Y=0\), a majority of 1 reveals that both \(U_i\)
equal 1. Given \(Y=1\), it reveals only \(C=\{U_1=1\text{ or }U_2=1\}\).
Conditional independence gives
\begin{align*}
 z_{10}&=z+a_1+a_2-d_-=\tfrac74D+O(\sqrt D),\\
 z_{11}&=z+d_++\log\frac{\Prob_1(C)}{\Prob_0(C)}
                     =\tfrac54D+O(\sqrt D).
\end{align*}
To see the second line, put \(p_i=\Prob_0(U_i=1)\). Step~4 of the
proof of Lemma~\ref{lem:ballots} gives \(p_i=\exp(-D+O(\sqrt D))\), and
\[
 \max_i p_i\le\Prob_0(C)\le p_1+p_2\le 2\max_i p_i .
\]
Since \(\Prob_1(C)\) tends to one, the event \(C\) contributes only
\(D+O(\sqrt D)\). Dissent reveals a second favorable decision of
precision about \(D\), at the cost of replacing \(d_+\) by \(-d_-\).
The net gain is \(D/2+O(\sqrt D)\). Fix \(D\) large enough that in
every group
\begin{equation}\label{eq:margin}
 \begin{aligned}
 z_{11}&>\Lambda, & z_{10}-z_{11}&>3\Lambda,\\
 \Prob_1(Y=0)&\le\tfrac18, & \Prob_0(Y=0)&\ge\tfrac34 .
 \end{aligned}
\end{equation}
For such \(D\), we can also ensure \(a_1+a_2\le3D\) and a log likelihood
ratio of at most \(-\lambda\) for a zero from either \(U_i\).

\medskip
\noindent\emph{Step 3. Make unanimity evidence of dissent.}\quad
Each candidate pair \(V,Y\) has \(d\) new, disjoint lists
of first movers. For every nonempty initial segment of each list, one agent
observes that segment and \(V,Y\). In list \(r\) of group \(j\), let
\(R_{jr}\) denote the actions in the shortest segment for which the sum
\(\tau\) of the \(\lambda^-\)'s in Lemma~\ref{lem:raw} exceeds
\(z_{11}+\Lambda\), and let \(E_{jr}\) be its observer's decision.
Thus \(-\tau\) is the contribution of the segment if every action is 0.
A common finite list length \(m_*\) suffices since \(\lambda^-\ge\lambda\)
and \(z_{11}\) is uniformly bounded for the chosen \(D\). By minimality and
\eqref{eq:margin},
\[
 z_{11}+\Lambda<\tau\le z_{11}+2\Lambda<z_{10}-\Lambda.
\]
After \((V,Y)=(1,0)\), even an all-zero segment and the least favorable
signal leave log odds at least \(z_{10}-\tau-\Lambda>0\). Hence every
\(E_{jr}\) is 1. After \((V,Y)=(1,1)\), an all-zero segment leaves log
odds at most \(z_{11}-\tau+\Lambda<0\), forcing 0. An all-one segment
still forces 1 since \(z_{11}>\Lambda\). Each segment is all zeros with
probability at least \(\eps^{m_*}\) in either state. Fix \(d\) large
enough that \((1-\eps^{m_*})^d\le1/8\).

Let \(\mathcal U=\{U_1=U_2=1\}\) and
\(\mathcal E_j=\{E_{j1}=\cdots=E_{jd}=1\}\). On \(\mathcal U\), \(V_j=1\)
regardless of \(Y_j\). Conditional on the state, \(Y_j\) is independent of
\(\mathcal U\), and the \(d\) lists are independent of one another and of
\((U_1,U_2,Y_j)\). Thus, given \(\mathcal U\), unanimity in group \(j\)
is certain if \(Y_j=0\) and has probability at most \(1/8\) if \(Y_j=1\).
Averaging over the unobserved \(Y_j\) gives
\begin{align*}
 \Prob_0(\mathcal E_j\mid\mathcal U)
    &\ge \Prob_0(Y_j=0)\ge\tfrac34,\\
 \Prob_1(\mathcal E_j\mid\mathcal U)
    &\le \Prob_1(Y_j=0)+(1-\eps^{m_*})^d\le\tfrac14 .
\end{align*}

\medskip
\noindent\emph{Step 4. Cover every feasible profile.}\quad
First suppose that both \(U_i\) and all \(E_{jr}\) equal 1. Observe just
these actions, leaving the \(Y_j\) and \(V_j\) hidden. Conditional on
\(\mathcal U\) and the state, the groups use disjoint private signals.
The evidence from \(U_1,U_2\) therefore enters once, while each group
contributes a separate conditional likelihood ratio. The total is
\[
 a_1+a_2+
 \sum_{j=1}^{b}\log
 \frac{\Prob_1(\mathcal E_j\mid\mathcal U)}
      {\Prob_0(\mathcal E_j\mid\mathcal U)}
 \le 3D-b\log 3 .
\]
For sufficiently large \(b\), this bound is at most \(-\log 2\).

If either \(U_i\) is 0, that action alone favors state 0. In the
remaining case, both \(U_i\) are 1 and some \(E_{jr}\) is 0. Then
\(V_j=1\), so an all-one \(R_{jr}\) would have forced \(E_{jr}=1\)
for either value of \(Y_j\). Some first mover in \(R_{jr}\) must have
chosen 0. Her action alone suffices by Lemma~\ref{lem:raw}. Thus some subset always has
log likelihood ratio at most \(-w_0\), where
\(w_0=\min\{\lambda,\log 2\}\).

For a subset favoring state 1, use a disjoint copy of the construction
with the state and action labels interchanged. This replaces \(z\) by
\(-z\) and reverses the likelihood ratios. The bounds on absolute log
likelihood ratios and the bounds in Lemma~\ref{lem:raw} are unchanged. As in \eqref{eq:hist}, the number
of local signals times \(\Lambda\) bounds both magnitudes from above.
\end{proof}

\subsection{The magnitude of belief changes}\label{sec:increment}

The evidence in Lemma~\ref{lem:opposite} may push beliefs past the
interval \(J\). To make a finer adjustment, consider a customer who
sees a set of purchases and some decisions hidden from an outside
observer. If she almost always buys given the visible purchases,
her purchase adds little evidence. It still adds some evidence if the
probability of a refusal differs across states.

\Needspace{11\baselineskip}
For a realized profile \(x\), write \(r(C)=\rho(x_C\mid y)\) for the
change in log odds from observing the actions of a fixed set \(C\).
Observing one more decision changes log odds by
\[
 r(C\cup\{j\})-r(C)=\rho(x_j\mid y,x_C).
\]

\begin{lemma}\label{lem:increment}
There exist a finite network and a constant \(\Delta_*>0\) such that,
for every \(y\) with \(z\in J\), every choice of tie rules, and every
feasible action profile, some subset \(C\) and agent \(j\notin C\)
satisfy
\[
 \Delta_*\le \big|r(C\cup\{j\})-r(C)\big|<\frac{\eta}{4}.
\]
\end{lemma}

Both observations can strongly favor the same state. What matters for
Lemma~\ref{lem:block} is the small, strictly positive distance between
the two changes in log odds.

\begin{proof}
In Figure~\ref{fig:increment}, \(j\) sees the first movers in \(C\)
and \(H\). An outsider \(n\) sees \(x_C\) in both panels and \(x_j\)
only in panel~(b). In neither panel does she see \(x_H\). We omit \(y\)
and private signals.

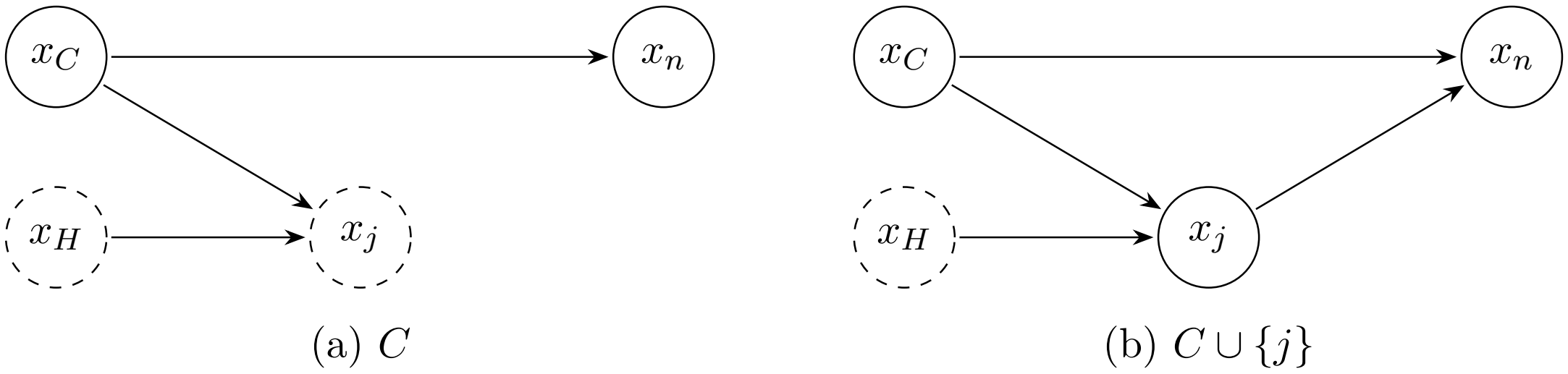
\begin{figure}[htbp]
\centering
\begin{tikzpicture}[
  action/.style={circle,draw,minimum size=9.2mm,inner sep=.8pt},
  link/.style={-{Stealth[length=1.9mm]},shorten >=1pt,shorten <=1pt},
  line width=.48pt]
  \foreach \p/\offset in {1/0,2/7.75}{
    \begin{scope}[xshift=\offset cm]
      \node[action] (visible) at (0,1.65) {\(x_C\)};
      \node[action,dashed] (hidden) at (0,0) {\(x_H\)};
      \node[action] (outside) at (5.55,1.65) {\(x_n\)};
      \ifnum\p=1
        \node[action,dashed] (extra) at (2.78,0) {\(x_j\)};
        \node at (2.78,-1) {(a) \(C\)};
      \else
        \node[action] (extra) at (2.78,0) {\(x_j\)};
        \draw[link] (extra) -- (outside);
        \node at (2.78,-1) {(b) \(C\cup\{j\}\)};
      \fi
      \draw[link] (visible) -- (outside);
      \draw[link] (visible) -- (extra);
      \draw[link] (hidden) -- (extra);
    \end{scope}
  }
\end{tikzpicture}
\caption{Dashed nodes are hidden from observer \(n\).}
\label{fig:increment}
\end{figure}

\noindent\emph{Step 1. Find \(C,H\), and \(j\) on a realized profile.}\quad
For a large integer \(K\) with \(K\lambda>z_*+\Lambda\), let
\[
 m_{\max}=\left\lceil\frac{K\Lambda+z_*+\Lambda+1}{\lambda}\right\rceil.
\]
The network contains \(2(K+m_{\max})\) first movers and one observer for
each subset of size between \(K+1\) and \(K+m_{\max}\). Each observer sees
precisely that subset's actions in addition to \(y\) and her own signal.

At least \(K+m_{\max}\) first movers take the same action. Suppose it is 1.
Let \(C\) consist of \(K\) of these first movers. Their actions contribute
\(v=r(C)\), with \(K\lambda\le v\le K\Lambda\) by Lemma~\ref{lem:raw}.
We want the hidden actions to be just numerous enough to overturn
these \(K\) ones if all of them were 0.

Among the remaining ones, in a fixed order, let \(m\) be the shortest
list length for which the sum \(g\) of the \(\lambda^-\)'s exceeds
\(v+z_*+\Lambda\). This sum measures how strongly the hidden actions would
favor state 0 if all were 0. By construction \(m\le m_{\max}\), and
\[
 v+z_*+\Lambda<g\le v+z_*+2\Lambda .
\]
Let \(H\) consist of those \(m\) first movers and take \(j\) to be the
agent assigned to \(C\cup H\). On this profile every member of \(H\)
chose 1, so \(v\ge K\lambda>z_*+\Lambda\) implies \(x_j=1\).

\medskip
\noindent\emph{Step 2. Compute the probability of dissent at fixed indices.}\quad
The realized profile identified \(C,H\), and \(j\). To value the extra
observation in panel~(b), hold these indices fixed and condition only on
what \(n\) sees in panel~(a). Write
\[
 r_i=\Prob_i(x_j=0\mid x_C=\mathbf{1}).
\]
Conditioning also on the realized \(x_H=\mathbf{1}\) would make both
probabilities zero. Instead, given \(y\) and the state, the first movers
in \(H\) are independent of those in \(C\), so we average over their
original action probabilities.

If all hidden actions are 0, even the most favorable signal leaves \(j\)
with log odds at most \(z+v-g+\Lambda<0\). This event has probability
at least \(\eps^m\). Each hidden 1 in place of a 0 raises log odds by
\(\lambda^++\lambda^-\ge2\lambda\). Thus, with \(t\) hidden ones, a
decision of 0 requires
\[
 0\ge z+v-g+2\lambda t-\Lambda
     \ge -2z_*-3\Lambda+2\lambda t.
\]
It follows that at most \(J_0=\lceil(2z_*+3\Lambda)/(2\lambda)\rceil\)
hidden actions can be 1. Each configuration with \(t\) ones has probability
at most \((1-\eps)^{m-t}\) by independence and Lemma~\ref{lem:raw}. Thus
\begin{equation}\label{eq:rare}
 \eps^{m_{\max}}\le r_0
 \le\sum_{t=0}^{\min(J_0,m)}\binom mt(1-\eps)^{m-t}.
\end{equation}
Since \(m\Lambda\ge g>v\ge K\lambda\), the number of hidden actions
grows with \(K\), while \(J_0\) stays fixed. The upper bound is at most
a polynomial in \(m\) times \((1-\eps)^m\), so it vanishes uniformly.

\medskip
\noindent\emph{Step 3. Compare dissent across states.}\quad
Dissent is rare, but we also need it to be strictly more likely in state
0. Let \(Z=\rho(x_H\mid y)+L(s_j)\). Conditional on the visible ones,
\(e^Z\) is the likelihood ratio of the hidden actions and \(j\)'s signal.
Any independent randomization at a tie contributes a factor of one.
On \(\{x_j=0\}\), optimality gives \(z+v+Z\le0\). Therefore
\[
 r_1=\E_0\big[e^Z\one_{\{x_j=0\}}\mid x_C=\mathbf{1}\big]
    \le e^{-z-v}r_0\le e^{z_*-K\lambda}r_0 .
\]
Fix \(K\) large enough that \(r_0\le1/2\), \(2r_0<\eta/4\), and
\(e^{z_*-K\lambda}\le1/2\) uniformly. The observed confirmation adds
\[
 \Delta=r(C\cup\{j\})-r(C)
       =\log\frac{1-r_1}{1-r_0}
       =\int_{r_1}^{r_0}\frac{du}{1-u}.
\]
Since \(r_1\le r_0/2\) and the integrand lies between 1 and 2,
\eqref{eq:rare} gives
\[
 \Delta_*:=\tfrac12\eps^{m_{\max}}\le r_0/2
 \le\Delta\le 2r_0<\eta/4 .
\]
Fixing \(K\) fixes \(m_{\max}\), so \(\Delta_*>0\) is uniform.
If the common action is 0, interchanging the state and action labels
gives the same bounds on the absolute change.
\end{proof}

\Needspace{8\baselineskip}
\begin{proof}[Proof of Lemma~\ref{lem:block}]
We use Lemma~\ref{lem:increment} to construct a sequence of small steps
and Lemma~\ref{lem:opposite} to shift it across both intervals in \eqref{eq:subset}.

\medskip
\noindent\emph{Step 1. Construct the sequence.}\quad
Let \(B\) bound the absolute log likelihood ratio of any subset in the
network of Lemma~\ref{lem:increment}. As in \eqref{eq:hist}, we may take
\(B\) to be the number of agents in that network times \(\Lambda\).
Take \(a\) copies of that network and \(b\) copies of the network in
Lemma~\ref{lem:opposite}, all disjoint, where
\[
 a\Delta_*>2(W+\eta),\qquad b w_0\ge aB .
\]
Fix a feasible profile. In each of the first \(a\) copies, order the two
values in Lemma~\ref{lem:increment} from smaller to larger, using their
signs. If observing \(j\) lowers log odds, switching to the larger value
means dropping \(j\) from the observed set. Start with
the sum \(S_0\) of the smaller values. For \(k=1,\ldots,a\), obtain
\(S_k\) from \(S_{k-1}\) by switching to the larger value in copy \(k\).
Then
\[
 \Delta_*\le S_k-S_{k-1}<\eta/4,\qquad
 S_a-S_0\ge a\Delta_*>2(W+\eta).
\]

\medskip
\noindent\emph{Step 2. Shift the sequence toward zero.}\quad
The midpoint \(t=(S_0+S_a)/2\) satisfies \(|t|\le aB\), though it need
not correspond to a subset. If \(t>0\), take negative contributions
from the other \(b\) copies until the midpoint reaches or crosses zero.
If \(t<0\), take positive ones. Each has magnitude in \([w_0,W]\), so
\(bw_0\ge aB\) guarantees a crossing and the overshoot is at most \(W\).
Use empty subsets in unused copies. The total shift \(s\) satisfies
\(|t+s|\le W\), with \(s=0\) if \(t=0\). Hence
\[
 S_0+s=(t+s)-\frac{S_a-S_0}{2}<-\eta,\qquad
 S_a+s=(t+s)+\frac{S_a-S_0}{2}>\eta .
\]

\noindent\emph{Step 3. Identify the two subsets.}\quad
The shift leaves each increment strictly below \(\eta/4\). Thus the
first term of the shifted sequence at or above \(-\eta/2\) lies in
\([-\eta/2,-\eta/4)\). Likewise, the first term at or above \(\eta/2\)
lies in \([\eta/2,3\eta/4)\). Each term is the log likelihood ratio
of a union of fixed subsets, one from each copy, by conditional
independence given \(y\) and the state. The two unions therefore satisfy
\eqref{eq:subset}.
\end{proof}

\section{The rate of learning}\label{app:rate}

\begin{proof}[Proof of Proposition~\ref{prop:rate}]
In the network of Section~\ref{sec:assem}, we choose the sample sizes
\begin{equation}\label{eq:sample}
 m_k=\left\lceil\exp\!\big(k(1+n_{k-2})\big)\right\rceil ,
 \qquad n_{-1}=0 .
\end{equation}
The last agent at stage \(k+2\) has index \(n_{k+2}\) and the same error
bound \eqref{eq:risk} as the first. It therefore suffices to compare
\(m_k\) with \(n_{k+2}\). With \(g_k\) groups at stage \(k\), we have
\begin{equation}\label{eq:rec}
 g_1=1,\qquad g_{k+1}=g_k\,2^{Mb_k},\qquad
 n_k=n_{k-1}+g_k(Mb_k+m_k).
\end{equation}
The stage lengths \(d_k=n_k-n_{k-1}\) satisfy \(d_{k+1}/d_k\ge
2^{Mb_k}\ge2\), since \(b_k,m_k\) are nondecreasing. Thus \(d_k\le
n_k\le2d_k\), \(n_k\ge2n_{k-1}\), and \(n_{k+1}/n_k\to\infty\). In
particular, by \eqref{eq:sizes} and geometric growth,
\[
 \log g_k=M(\log 2)\sum_{i=1}^{k-1}b_i=O(1+n_{k-2}) .
\]

Let \(\nu_k=\log(1+n_k)\). Equations~\eqref{eq:sizes}, \eqref{eq:sample},
and~\eqref{eq:rec} imply
\begin{equation}\label{eq:vgrowth}
 \nu_k\le\max\{\nu_{k-1},\, k(1+n_{k-2})\}+O(1+n_{k-2}).
\end{equation}
Replacing the maximum by the sum and iterating, we obtain
\(\nu_k=O(k(1+n_{k-2}))\), since \(\sum_{i=1}^k(1+n_{i-2})=O(1+n_{k-2})\).
Applied at \(k-1\), this implies \(\nu_{k-1}=o(k(1+n_{k-2}))\) because
\(n_{k-2}/n_{k-3}\to\infty\). Returning to \eqref{eq:vgrowth} and using
\(n_k\ge m_k\) gives
\[
 \log n_k=(k+O(1))(1+n_{k-2}).
\]
Consequently,
\begin{align*}
 \log\log n_{k+2}
   &=\log n_k+\log k+O(1)\\
   &=\big(1+O(1/k)\big)\log m_k .
\end{align*}
For every fixed \(0<\alpha<1\),
\[
 \log\frac{m_k}{(\log n_{k+2})^\alpha}
    =\big(1-\alpha+O(1/k)\big)\log m_k\longrightarrow\infty.
\]
Every agent \(n\) at stage \(k+2\) satisfies \(n\le n_{k+2}\). The ratio of
the bound in \eqref{eq:risk} to \(\exp(-(\log n)^\alpha)\) is therefore at
most \(\exp(-\eps^2m_k/2+(\log n_{k+2})^\alpha)\), which tends to zero. This
proves \eqref{eq:rate}.
\end{proof}

\section{Uniform learning and heterogeneous signals}\label{app:uniform}

\begin{proof}[Proof of Proposition~\ref{prop:uniform}]
Under \eqref{eq:tails}, a first mover with social log odds in
\(J=[z_0-\eta,z_0+\eta]\) takes each action with probability at least
\(c\) in either state. Restricting \eqref{eq:cov} to pairs of signals
in opposite tails gives
\[
 u_1-u_0\ge c^2\big(e^{-z_0+\eta}-e^{-z_0-\eta}\big)>0 .
\]
Thus the same \(\eps,\lambda\) in Lemma~\ref{lem:raw} work throughout the
class. Indeed, \(u_1-u_0\ge\eps\) implies that \(u_1/u_0\) and
\((1-u_0)/(1-u_1)\) are both at least \(1+\eps\).

With \(\bar\Lambda\) as the common bound on private log likelihood ratios,
the argument in Lemma~\ref{lem:ballots} is uniform. The probability gap
bounds the factor at \(\xi=1/2\) away from one, and the bounds on individual log
likelihood ratios give uniform moment bounds in \eqref{eq:moments}. Hence
the list lengths and the threshold for large \(D\) can be chosen uniformly.
In Lemma~\ref{lem:opposite}, the same \(D\) then suffices for
\eqref{eq:margin}, so the lengths of the additional lists, the number of
observers per group and the number of groups can all be fixed in advance.
Lemma~\ref{lem:increment} and the proof of Lemma~\ref{lem:block} use only
these bounds and \(J\). Because the network includes every candidate subset,
its links are the same throughout the class.

With \(\bar\Lambda\) in place of \(\Lambda\), \eqref{eq:sizes} and
\eqref{eq:sample} fix all stage lengths. The choice of a responsive group
and the threshold for evaluating its sample may depend on the true laws,
which agents know. The error bound in \eqref{eq:risk} and the rate derived
in Appendix~\ref{app:rate} are uniform.
\end{proof}

The same network works for conditionally independent signals with a
commonly known sequence of distributions \((F_{0n},F_{1n})\) satisfying
the bounds in Proposition~\ref{prop:uniform} at each date. More generally, a
common bound on absolute private log likelihood ratios and the bounds of
Lemma~\ref{lem:raw} for all first movers throughout \(J\) suffice.
The change of measure in Lemma~\ref{lem:ballots}
treats each factor separately. Lemma~\ref{lem:opposite} bounds the
probability of each all-zero list separately, and \eqref{eq:rare} uses a
common bound on each hidden action. The difference \(\mu_1(h)-\mu_0(h)\) in
the proof of \eqref{eq:risk} is an average of individual gaps, each at least
\(\eps\). All bounds are therefore uniform over such sequences of signal
distributions and their equilibria.

\section{Boundary priors and tie-breaking}\label{app:scope}

When one endpoint of the private belief distribution equals \(1/2\), a
constant action is optimal at the prior. An atom at that endpoint allows
an indifferent agent to convey information in some equilibria.

\Needspace{5\baselineskip}
\begin{proposition}\label{prop:boundary}
Suppose \(\blo=1/2\) or \(\bhi=1/2\). There is a deterministic network on
which asymptotic learning occurs in some Bayesian equilibrium if and only if
\(\Prob(p_n=1/2)>0\).
\end{proposition}

\begin{proof}
Suppose \(\blo=1/2\). Without the atom, action 1 is strictly optimal almost
surely for an agent with no social information. By induction every agent
chooses 1 almost surely in every equilibrium.

With the atom, agents can break ties in favor of 0. Choosing best responses
in order with this tie rule yields an equilibrium on any network. For
small \(\eta>0\), an agent with \(p_n=1/2\) chooses 0 throughout
\(J=[z_0-\eta,z_0]\), while a fixed upper tail of private beliefs forces 1.
Both events have positive probability in each state. The proof of
Lemma~\ref{lem:raw} thus gives uniform bounds on this one-sided interval.
The rest of Lemma~\ref{lem:block} uses only these bounds and bounded
social and private log odds.

The target interval for the change relative to the prior in \eqref{eq:sum}
is now \([-\eta,0]\). For \(\rho(h)>0\), successive negative increments
enter the interval at the first crossing of zero. For \(\rho(h)<-\eta\),
positive increments do so at the first crossing of \(-\eta\). Otherwise
empty subsets suffice. Each increment is smaller in magnitude than the
width of the interval, and \eqref{eq:sizes} supplies enough copies. The
error bound follows as before. The case \(\bhi=1/2\) follows by reversing
the state and action labels and favoring 1 at ties.
\end{proof}

\clearpage
\printbibliography

@article{ADLO,
  author  = {Acemoglu, Daron and Dahleh, Munther A. and Lobel, Ilan and Ozdaglar, Asuman},
  year    = {2011},
  title   = {Bayesian Learning in Social Networks},
  journal = {The Review of Economic Studies},
  volume  = {78},
  number  = {4},
  pages   = {1201--1236},
  doi     = {10.1093/restud/rdr004}
}

@article{ArieliMueller,
  author  = {Arieli, Itai and Mueller-Frank, Manuel},
  year    = {2019},
  title   = {Multidimensional Social Learning},
  journal = {The Review of Economic Studies},
  volume  = {86},
  number  = {3},
  pages   = {913--940},
  doi     = {10.1093/restud/rdy029}
}

@article{Bahar,
  author  = {Bahar, Gal and Arieli, Itai and Smorodinsky, Rann and Tennenholtz, Moshe},
  year    = {2020},
  title   = {Multi-Issue Social Learning},
  journal = {Mathematical Social Sciences},
  volume  = {104},
  pages   = {29--39},
  doi     = {10.1016/j.mathsocsci.2020.01.006}
}

@article{Banerjee,
  author  = {Banerjee, Abhijit V.},
  year    = {1992},
  title   = {A Simple Model of Herd Behavior},
  journal = {The Quarterly Journal of Economics},
  volume  = {107},
  number  = {3},
  pages   = {797--817},
  doi     = {10.2307/2118364}
}

@article{BHW,
  author  = {Bikhchandani, Sushil and Hirshleifer, David and Welch, Ivo},
  year    = {1992},
  title   = {A Theory of Fads, Fashion, Custom, and Cultural Change as Informational Cascades},
  journal = {Journal of Political Economy},
  volume  = {100},
  number  = {5},
  pages   = {992--1026},
  doi     = {10.1086/261849}
}

@article{BHTW,
  author  = {Bikhchandani, Sushil and Hirshleifer, David and Tamuz, Omer and Welch, Ivo},
  year    = {2024},
  title   = {Information Cascades and Social Learning},
  journal = {Journal of Economic Literature},
  volume  = {62},
  number  = {3},
  pages   = {1040--1093},
  doi     = {10.1257/jel.20241472}
}

@inproceedings{CHT,
  author    = {Cheng, Yu and Hann-Caruthers, Wade and Tamuz, Omer},
  year      = {2018},
  title     = {A Deterministic Protocol for Sequential Asymptotic Learning},
  booktitle = {2018 {IEEE} International Symposium on Information Theory ({ISIT})},
  pages     = {1735--1738},
  doi       = {10.1109/ISIT.2018.8437859}
}

@inproceedings{LuEtAl,
  author     = {Lu, Kevin and Chong, Jordan and Lu, Matt and Gao, Jie},
  year       = {2026},
  title      = {Enabling Asymptotic Truth Learning in a Social Network},
  booktitle  = {Web and Internet Economics ({WINE} 2024)},
  series     = {LNCS},
  number     = {15534},
  pages      = {530--547},
  doi        = {10.1007/978-3-032-08560-3_30},
  eprinttype = {arxiv},
  eprint     = {2410.04317},
  usera      = {Full version}
}

@article{SmithSorensen,
  author  = {Smith, Lones and S{\o}rensen, Peter},
  year    = {2000},
  title   = {Pathological Outcomes of Observational Learning},
  journal = {Econometrica},
  volume  = {68},
  number  = {2},
  pages   = {371--398},
  doi     = {10.1111/1468-0262.00113}
}

@inproceedings{SSS,
  author     = {Su, Shih-Tang and Subramanian, Vijay G. and Schoenebeck, Grant},
  year       = {2019},
  title      = {Social Learning with Questions},
  booktitle  = {Proceedings of the 14th Workshop on the Economics of Networks, Systems and Computation ({NetEcon})},
  eid        = {9},
  doi        = {10.1145/3338506.3340267},
  eprinttype = {arxiv},
  eprint     = {1811.00226},
  usera      = {Working paper}
}

@unpublished{Sugano,
  author = {Sugano, Tohya},
  year   = {2026},
  title  = {Social Learning from Collective Decisions},
  note   = {Unpublished manuscript, University of Tokyo}
}

@article{Xu,
  author  = {Xu, Wenji},
  year    = {2025},
  title   = {Social Learning through Coarse Signals of Others' Actions},
  journal = {Journal of Economic Theory},
  volume  = {229},
  eid     = {106066},
  doi     = {10.1016/j.jet.2025.106066}
}
\end{document}